\documentclass[a4paper,12pt]{article}
\usepackage{jheppub}
\usepackage{mathtools}
\usepackage{array}
\usepackage{hyperref}

\newcommand{\Ad}{\mathrm{Ad}}
\providecommand{\Tr}{}\renewcommand{\Tr}{\mathrm{Tr}}
\newcommand{\g}{\mathfrak{g}}
\providecommand{\h}{}\renewcommand{\h}{\mathfrak{h}}
\providecommand{\m}{}\renewcommand{\m}{\mathfrak{m}}
\newcommand{\kt}{\mathfrak{t}}
\newcommand{\AR}{\mathcal A_{R}}
\newcommand{\AL}{\mathcal A_{L}}

\title{Worldsheet TFTs Near Spacetime Singularities}

\author{Yaron Oz}
\author{and Yoav Zigdon}

\affiliation{School of Physics and Astronomy, Tel-Aviv University, Tel-Aviv 69978, Israel}

\emailAdd{yaronoz(at)tauex.tau.ac.il}
\emailAdd{yoavzi(at)tauex.tau.ac.il}

\abstract{Many exact string backgrounds described by gauged WZW models have spacetime singularities that arise when the gauge fields are eliminated at loci where their mass matrix degenerates. Keeping the gauge fields, we give a consistent description of the stabilizer degrees of freedom at the singular locus. When the degeneracy is caused by an unbroken gauge symmetry $K$, the action restricted to fluctuations along $K$ is exactly that of a $K/K$ gauged WZW model, whose term linear in the fluctuation is a BF theory of rank $\dim K$. This restriction is a consistent classical truncation: every solution of the $K/K$ model solves the full gauged WZW equations. The BF coupling persists in the full fluctuation expansion. The number of independent zero modes of the mass matrix can exceed $\dim K$: the additional, accidental zero modes require null directions transverse to the gauged algebra, can be chiral and need not have BF form. These results extend to all anomaly-free asymmetric gaugings for which the invariant form is nondegenerate on the gauged algebra and on the stabilizer, including axial ones and the Nappi--Witten CFT. We also relate the degeneracy to poles and curvature singularities of the target space.}


\begin{document}
\maketitle

\section{Introduction}
\label{sec:intro}

String theory resolves some spacetime singularities by new light degrees of freedom, as for the conifold~\cite{Strominger1995}, and holography and matrix quantum mechanics provide dual quantum descriptions of others~\cite{Polchinski1999,Maldacena2001}. The worldsheet formalism constitutes another approach to understand and resolve spacetime singularities. In this paper, one of the questions we answer  is: when an exact worldsheet CFT has a singular sigma-model target, what is the worldsheet description at the singular locus itself?

Gauged WZW models~\cite{GawedzkiKupiainen} are a natural laboratory to address this question. A subset of these exact CFTs have sigma-model geometries that are singular: examples are the bell of $SU(2)_k/U(1)$~\cite{Kiritsis:1991zt}, the Lorentzian $SL(2,\mathbb R)_k/U(1)$ black hole~\cite{Witten1991,Elitzur1990,Mandal1991}, the Euclidean trumpet, and the Nappi--Witten closed Universe solution with a big bang and big crunch singularities, given by the coset $(SL(2,\mathbb R)\times SU(2))/(U(1)\times U(1))$~\cite{NappiWitten,ElitzurGiveonKutasovRabinovici}. Witten expanded the action of the $SL(2,\mathbb R)_k/U(1)$ gauged WZW model near the singularity $uv=1$ and found a nearly topological field theory, where the leading order term can be obtained by a dimensional reduction of a $U(1)$ Chern--Simons theory~\cite{Witten1991}. Eguchi proposed that singularities are generally described by TFTs and, in the twisted $\mathcal N=2$ coset, identified the black hole singularity with fixed points of the BRST symmetry~\cite{Eguchi1991}. Ginsparg and Quevedo related target space singularities of $G/H$ models to fixed points of the $H$ action~\cite{GinspargQuevedo}, and Bars and Sfetsos analysed them globally~\cite{BarsSfetsos}.

The mechanism behind these singularities is simple. The target space geometry is not fundamental: it is obtained by integrating out the gauge field of the gauged WZW model construction~\cite{GawedzkiKupiainen,KarabaliSchnitzer,Tseytlin}, which requires inverting the gauge-field mass matrix, for vector gauging
\begin{equation}
\Sigma_{ab}(g)=\Tr\big(T_a\,gT_bg^{-1}-T_aT_b\big)~, 
\label{eq:Sigmaintro}
\end{equation}
where $T_a,T_b$ are generators of the Lie algebra of the group $H$, $g$ is an element of $G$. For elements $g$ where  $\det\Sigma=0$, the elimination fails. Approaching such loci, the eliminated metric and $B$-field can diverge, although the CFT is perfectly well defined. The dilaton exhibits a logarithmic singularity. A singular sigma model therefore signals a failure of the variables rather than of the theory. The question is what replaces it at $\det\Sigma=0$.

\begin{figure}[t]
  \centering
  \includegraphics[width=0.85\textwidth]{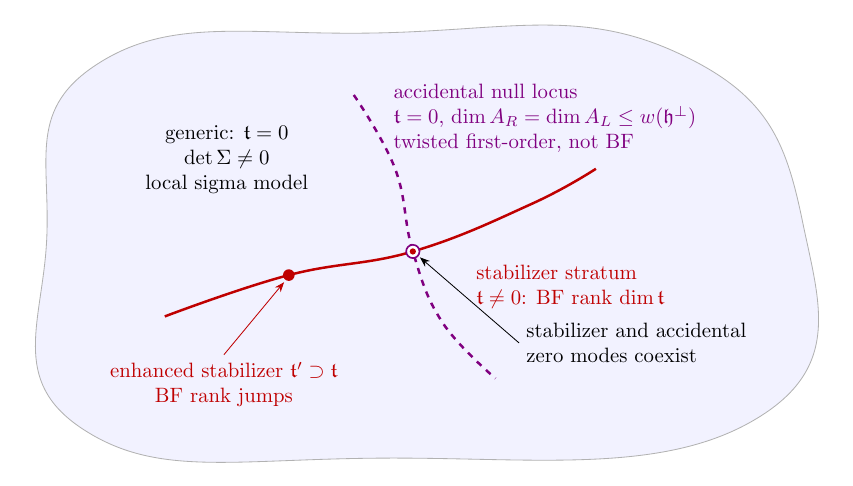}
  \caption{Schematic of the field space. On the generic region $\det\Sigma\neq0$ and the gauge fields can be eliminated. Inside $\{\det\Sigma=0\}$ there are stabilizer strata, where the BF rank equals $\dim\mathfrak t$ and jumps on enhanced strata, and accidental null loci, where the BF rank is zero and the first-order couplings are twisted and can be chiral. The two kinds of zero mode can coexist. Explicit examples are shown in Figure~\ref{fig:degeneracy}.}
  \label{fig:schematic}
\end{figure}

\paragraph{Results.} Let $K\subset H$ be the stabilizer of a configuration $g_0$ and $\kt$ its Lie algebra.
\begin{enumerate}
\item \emph{Exact $K/K$ structure and universal BF coupling.} On the field space of fluctuations along $K$, the gauged action is exactly a $K/K$ gauged WZW model about the identity (Section~\ref{sec:BF}). Its term linear in the fluctuation is a BF theory,
\begin{equation}
S^{(1)}=\frac{ik}{2\pi}\int d^2z\,\Tr_{\kt}\big(\phi F_{z\bar z}\big)~,
\label{eq:introBF}
\end{equation}
of rank $\dim\kt$. The BF term is only the $O(\phi)$ part; the complete stabilizer-restricted theory, including all higher orders, is the $K/K$ model. In short: \emph{the stabilizer-restricted action is exactly $K/K$, and its BF coupling persists universally in the full fluctuation expansion}. Classically the restriction is a consistent truncation, so every $K/K$ solution is a solution of the full model; we do not claim that the stabilizer variables decouple dynamically from the transverse fluctuations. The BF rank is set by the unbroken gauge symmetry, not by the corank of $\Sigma$ (the number of independent zero modes of $\Sigma$), and it jumps when the stabilizer is enhanced, up to a non-abelian BF theory.
\item \emph{The origin of a zero mode matters.} A vanishing gauge-field mass does not by itself signal topological (BF) structure. The corank of $\Sigma(g_0)$ exceeds $\dim\kt$ only through zero modes whose displacement is a null vector transverse to the gauged algebra. Their number is bounded by the Witt index of that space, they can differ between the two chiral components of the gauge field, and their first-order couplings need not have BF form. They require an indefinite invariant form, as in cosets with noncompact factors.
\item \emph{All anomaly-free asymmetric gaugings.} With the stabilizer replaced by a twisted stabilizer, the classification holds for every anomaly-free asymmetric gauging whose invariant form is nondegenerate on the gauged algebra and on the (twisted) stabilizer, including axial gaugings and the Nappi--Witten model. There the BF multiplier has a kinetic term, and integrating it out gives a non-local representation of the same stabilizer-restricted action.
\item \emph{Geometry.} A pole of $\Sigma^{-1}$ reaches the metric or $B$-field only if it survives contraction with the currents. Conversely, a curvature singularity at a finite point of $G$ requires $\det\Sigma=0$, provided the induced metric is nondegenerate wherever $\det\Sigma\neq0$. For two-dimensional targets with a simple rank drop, and in a constant-residue approximation, the curvature pole order is fixed by the degeneracy type of the metric residue.
\end{enumerate}
The structure is summarized in the panel below, where $R$ is the string-frame Ricci scalar, and sketched in Figure~\ref{fig:schematic}:
\begin{center}
\fbox{\begin{minipage}{0.94\textwidth}
\centering
\vspace{4pt}
$\det\Sigma\neq0:\ \ S[g,A]\ \xrightarrow{\ \text{integrate out }A\ }\ \text{local sigma model }(G_{\mu\nu},\,B_{\mu\nu},\,\Phi)$\\[10pt]
$\det\Sigma=0:\quad
\text{stabilizer modes}\ \longrightarrow\ \underbrace{K/K\ \supset\ \tfrac{ik}{2\pi}\!\int\Tr_{\kt}(\phi F)}_{\text{exact on stabilizer directions}}$\\[6pt]
$\phantom{\det\Sigma=0:}\quad\text{accidental modes}\ \longrightarrow\ \underbrace{\text{chiral first-order sector}}_{\text{non-universal}}$\\[10pt]
$\Sigma^{-1}\text{ pole}\ \xrightarrow{\ \text{not automatic}\ }\ G+B\text{ pole}\ \xrightarrow{\ \text{not automatic}\ }\ R\text{ pole}$\\[6pt]
$R\text{ pole at finite }G\ \Longrightarrow\ \det\Sigma=0\quad(\text{nondegenerate induced metric})$
\vspace{4pt}
\end{minipage}}
\end{center}

\paragraph{What is learned.} That the exact CFT is well defined at a singular locus is known. What is new is a consistent topological description of the \emph{stabilizer degrees of freedom} there, and an explanation of why it is topological. Where the elimination fails because of an unbroken gauge symmetry, the gauge fields that can no longer be eliminated pair with the stabilizer fluctuations. On the stabilizer directions they form exactly a $K/K$ model whose leading coupling is BF theory, and this restriction is a consistent classical truncation. Within it there are no local propagating modes, because the same symmetry that obstructs the elimination also gauges them away. This does not characterize the complete theory at the singularity. Transverse fluctuations generally remain dynamical and interact with the stabilizer variables, and we do not claim that the full theory becomes topological. Nor is this description automatic. A zero mode of $\Sigma$ produces it only when the zero mode comes from an unbroken gauge symmetry; accidental zero modes, which occur at points of the very same degeneracy locus, yield chiral first-order couplings that need not have BF form. For the Nappi--Witten big bang and big crunch, in particular, the nearly topological worldsheet action follows from this general twisted-stabilizer mechanism rather than from special features of the cosmological background (Section~\ref{sec:locality}). The singular locus is thus resolved at the level of description of its stabilizer sector. We do not claim dynamical propagation through the would-be singularity (Section~\ref{sec:discussion}).

\paragraph{Relation to previous work.} The derivation of gauged-WZW backgrounds by integrating out the gauge field is due to Tseytlin~\cite{Tseytlin}; the link between singularities and fixed points of the gauge action to Ginsparg--Quevedo~\cite{GinspargQuevedo} and Bars--Sfetsos~\cite{BarsSfetsos}. Nilpotent gaugings of $SL(2,\mathbb R)$, the setting of our accidental example, are familiar from the Toda/$W$-algebra literature~\cite{BalogFeher}, and the topological character of $G/G$ models is established in~\cite{SpiegelglasYankielowicz,BlauThompson,WittenHolomorphic,NakatsuSugawara}. Moore, Rabinovici and Singh ~\cite{MooreRabinoviciSingh} recently showed that gauged WZW models contain an exact topological sector beyond the Goddard, Kent, and Olive (GKO) coset ~\cite{Goddard:1984vk},\cite{Goddard:1986ee}. Our question is complementary and local: how topological degrees of freedom appear in the gauged action where the gauge-field quadratic form degenerates.  The mechanism shares two features with Strominger's resolution of the conifold singularity~\cite{Strominger1995}. First, in both cases the singularity arises from integrating out degrees of freedom that become massless at the singular locus: D-branes wrapped on the vanishing cycle, charged under the Ramond--Ramond gauge fields, in the conifold, and the worldsheet gauge fields here. Second, keeping these degrees of freedom gives a well-defined description: the low-energy effective action including the light charged states is nonsingular, just as the gauged WZW action with the gauge fields kept is well defined where the sigma model is not. The analogy is structural only; here the light fields are worldsheet, not spacetime, degrees of freedom.
To our knowledge, the stabilizer/accidental decomposition of the kernel, the identification of the BF rank with $\dim\kt$, the exact $K/K$ structure of the stabilizer sector, and the Witt bound on accidental modes have not been formulated before.

\paragraph{Organization.} Section~\ref{sec:setup} reviews vector-gauged WZW models and fixes conventions. Section~\ref{sec:main} describes fluctuations about zeros of $\det \Sigma$ that come from elements that commute with the Lie algebra of $H$.  Section~\ref{sec:strat} classifies the remaining, accidental, zero modes. Section~\ref{sec:twisted} extends all our results to asymmetric gaugings. Section~\ref{sec:GG} treats $G/G$, and Section~\ref{sec:locality} the expansion beyond leading order and the Nappi--Witten cosmology. Section~\ref{sec:metric} relates the degeneracy to target space poles and curvature, and Section~\ref{sec:discussion} discusses open problems. Appendix~\ref{app:details} collects technical derivations.

\section{Setup}
\label{sec:setup}
The bulk of the statements in the paper are classical (large $k$) and local in field space.
We treat vector gauging $g\mapsto h^{-1}gh$ here and general asymmetric gaugings in Section~\ref{sec:twisted}. The invariant form
\begin{equation}
    \langle X,Y\rangle:=\Tr(XY)~,
\end{equation}
is assumed nondegenerate on $\g$ and on the gauged algebra $\h$, so that $\g=\h\oplus\h^{\perp}$. We use Hermitian generators, $[T_a,T_b]=if^{c}{}_{ab}T_c$, normalized as $\Tr(T_aT_b)=\delta_{ab}$ when the induced form is definite; the general statements require only its nondegeneracy.

\paragraph{Action.} In the conventions of \cite{Bars:1991pt}, the action of a vector-gauged WZW model of level $k$ is
\begin{equation}
S[g,A]=S_{\rm WZW}[g]-\frac{k}{2\pi}\int d^2z\,\Big[A^a_{\bar z}J^a_z-A^a_zJ^a_{\bar z}+A^a_{\bar z}\,\Sigma_{ab}(g)\,A^b_z\Big]~,
\label{eq:action}
\end{equation}
where $S_{\rm WZW}[g]$ is given by
\begin{equation}
 S_{\rm WZW}[g] = \frac{k}{4\pi}\int d^2 z ~\text{Tr}\Big( g^{-1} \bar{\partial} g g^{-1} \partial g \Big)-\frac{k}{12\pi} \int_B \text{Tr}\Big( g^{-1} d g \wedge g^{-1} dg\wedge g^{-1}dg \Big)~,   
\end{equation}
with $B$ a three-dimensional manifold with the worldsheet as its boundary.
The currents and mass matrix are defined in
\begin{equation}
J^a_z=\Tr\big(T_a\,\partial g\,g^{-1}\big)~,\qquad
J^a_{\bar z}=\Tr\big(T_a\,g^{-1}\bar\partial g\big)~,
\label{eq:currents}
\end{equation}
\begin{equation}
    \Sigma_{ab}(g)=\Tr\big(T_a(\Ad_g-1)T_b\big)~,
\end{equation}
where $\Ad_g T_b\equiv gT_b g^{-1}$.

The action is invariant under the gauge transformations
\begin{equation}
g\to h^{-1}gh~,\qquad A\to h^{-1}Ah-h^{-1}dh~,
\label{eq:gauge}
\end{equation}
infinitesimally $\delta A=i[A,\varepsilon]-i\,d\varepsilon$ for $h=e^{i\varepsilon}$. The covariant field strength is
\begin{equation}
F_{z\bar z}=\partial A_{\bar z}-\bar\partial A_z+[A_z,A_{\bar z}]~,\qquad
F^a_{z\bar z}=\partial A^a_{\bar z}-\bar\partial A^a_z+if^{a}{}_{bc}A^b_zA^c_{\bar z}~,
\label{eq:F}
\end{equation}
with $\delta F=i[F,\varepsilon]$ (Appendix~\ref{app:gauge}).

\paragraph{Elimination.} The gauge-field equations are algebraic,
\begin{equation}
\Sigma_{ab}\,A_z ^b=-J_z ^a ~,\qquad \Sigma^{T} _{ab}A_{\bar z} ^b=J_{\bar z} ^a~.
\label{eq:EL}
\end{equation}
When $\det\Sigma\neq0$, eliminating $A$ gives the local sigma model~\cite{Tseytlin}
\begin{equation}
S_{\rm eff}[g]=S_{\rm WZW}[g]-\frac{k}{2\pi}\int d^2z\;J^a_{\bar z}\,(\Sigma^{-1})_{ab}\,J^b_z ~.
\label{eq:Seff}
\end{equation}
At $\det\Sigma=0$ the elimination fails. By Eq.~\eqref{eq:EL}, the right kernel $\ker\Sigma$ obstructs the elimination of $A_z$ and the left kernel $\ker\Sigma^{T}$ that of $A_{\bar z}$; both have dimension $\mathrm{corank}\,\Sigma$.

\paragraph{Stabilizer and fluctuations.} For $g_0\in G$, the stabilizer $K\subset H$ is the subgroup of gauge transformations leaving $g_0$ fixed. Its Lie algebra is
\begin{equation}
\kt=\{X\in\h:\ \Ad_{g_0}X=X\}~.
\label{eq:stab}
\end{equation}
In all cases considered, the form is nondegenerate on $\kt$, and we write $\h=\kt\oplus\m$ orthogonally. Fluctuations are parametrized as $g=g_0e^{i\phi^AT_A}$. For real forms such as $\mathfrak{sl}(2,\mathbb R)$ we use a real exponent, $g=g_0e^{\phi^AT_A}$, so that $g$ stays in the real group; the two conventions are related by analytic continuation.

\paragraph{Expansion scheme.} We expand in the \emph{amplitude} of the fluctuation $\phi$, which parametrizes the deviation from the degeneracy locus, keeping all worldsheet derivatives; a superscript $(n)$ denotes the term of order $\phi^n$. This is not a derivative expansion: terms of order $\phi^2$ include the scalar kinetic term as well as couplings $A\phi\partial\phi$ and $\phi^2AA$. On the stabilizer-restricted field space the action is known exactly (Section~\ref{sec:BF}), so no truncation is needed there: the BF action is its term linear in $\phi$, while the complete stabilizer-restricted theory, including the $O(\phi^2)$ terms above, is the $K/K$ model. We take $g_0$ constant unless stated otherwise (Section~\ref{sec:moving}).

\section{The stabilizer sector}
\label{sec:main}

\subsection{Gauge fields along the stabilizer are massless}\label{sec:stabilizerblock}
Every row and column of $\Sigma(g_0)$ with a stabilizer index vanishes:
\begin{equation}
\Sigma_{ab}(g_0)=0\qquad\text{if }a\in\kt\text{ or }b\in\kt ~.
\label{eq:stabblock}
\end{equation}
For $b\in\kt$ this is $\Ad_{g_0}T_b=T_b$; for $a\in\kt$ it follows from the cyclicity of the trace, $\Tr(T_a\Ad_{g_0}T_b)=\Tr(\Ad_{g_0}^{-1}(T_a)\,T_b)$, and the last expression is $\Tr\big( T_a T_b\big)$ as $a\in \kt$. Hence $\kt\subset\ker\Sigma(g_0)\cap\ker\Sigma^T(g_0)$, and the gauge fields along $\kt$ have no mass term.
\subsection{Exact \texorpdfstring{$K/K$}~ structure of the stabilizer sector and the BF block}
\label{sec:BF}
Let $g_0$ be constant with stabilizer $K$, and restrict the fluctuations to the stabilizer directions, $g=g_0\,q$ with $q\in K$,
keeping the full gauge field $A=A^{\kt}+A^{\m}$. On this restricted field space the gauged action takes the exact form
\begin{equation}
S[g_0q,A]=S_{K/K}[q,A^{\kt}]-\frac{k}{2\pi}\int d^2z\;A^{\m}_{\bar z}\,\Sigma_{\m\m'}(g_0q)\,A^{\m'}_z ~,
\label{eq:factor}
\end{equation}
where $S_{K/K}$ is the vector-gauged $K/K$ WZW model, of the form Eq.~\eqref{eq:action} with $(G,H)\to(K,K)$, at the level induced by the embedding, and $\m,\m'$ run over a basis of $\m$ ($\Sigma_{\m\m'}$ need not be diagonal).

To derive Eq.~\eqref{eq:factor}, note first that since $g_0$ is constant the Polyakov--Wiegmann cross term of the WZW action vanishes, so $S_{\rm WZW}[g_0q]=S_{\rm WZW}[g_0]+S_{\rm WZW}[q]=S_{\rm WZW}[q]$; here $S_{\rm WZW}[g_0]=0$, because the kinetic term vanishes for constant $g_0$ and the Wess--Zumino term vanishes for its constant extension. Since $g_0$ commutes with $K$, for $a\in\kt$
\begin{equation}
J^a_z=\Tr(T_a\,\partial q\,q^{-1})~,\qquad J^a_{\bar z}=\Tr(T_a\,q^{-1}\bar\partial q)~,
\end{equation}
\begin{equation}
    \Sigma_{ab}(g_0q)=\Tr\big(T_a(\Ad_q-1)T_b\big)~,\quad a,b\in\kt~,
\end{equation}
which are the $K/K$ data. For $a\in\m$, the currents vanish because $\partial q\,q^{-1},q^{-1}\bar\partial q\in\kt\perp\m$. The mixed entries also vanish: $\Sigma_{am}(g_0q)=\Tr(T_a\Ad_qT_m)=0$, because $\Ad_q$ preserves $\h$ and $\kt^{\perp}$; and $\Sigma_{ma}(g_0q)=\Tr(T_m\Ad_{g_0}\Ad_qT_a)=0$, because $\Ad_qT_a\in\kt$ is fixed by $\Ad_{g_0}$.

Equation \eqref{eq:factor} is a statement about the restricted field space $g\in g_0K$. We show next that this restriction is a consistent classical truncation, derive the BF coupling, and summarize at the end of Section~\ref{sec:BFmix} which statements about the stabilizer sector are established and which are not.

\paragraph{Consistent truncation.} The restriction
\begin{equation}
    g= g_0 q ~,~ A^{\m} =0~,
\end{equation}
is a consistent truncation of the classical equations of motion. Every classical solution of the $K/K$ model, for arbitrary worldsheet dependence $q(z,\bar z)$ allowed by the equations of motion, is therefore a classical solution of the full gauged WZW model.

To show this, write $g=g_0\,q\,e^{\psi}$ with $\psi\in\kt^{\perp}\subset\g$, the orthogonal complement in $\g$. Then show that every term of the full action linear in $(\psi,A^{\m})$ vanishes at $\psi=0$, $A^{\m}=0$. Two facts are used: $\kt$ is a subalgebra, and $\Ad_q$ preserves both $\kt$ and $\kt^{\perp}$.
\begin{itemize}
\item \emph{WZW term and the Wess--Zumino term.} Under $g\to g\,e^{\psi}$ the complete variation of the WZW action is local:
\begin{equation}
\delta S_{\rm WZW}=\frac{k}{2\pi}\int d^2z\,\Tr\big(\psi\,\partial(g^{-1}\bar\partial g)\big)+O(\psi^2)~,
\end{equation}
For constant $g_0$, $g^{-1}\bar\partial g=q^{-1}\bar\partial q\in\kt$ for any $q(z,\bar z)$. Its derivative is again $\kt$-valued, so the integrand vanishes since $\psi\perp\kt$. The Wess-Zumino term has a linear variation proportional to $\frac{k}{4\pi}\int_B \Tr\Big( d\psi\wedge q^{-1} dq \wedge q^{-1} dq\Big)$ which vanishes. Equivalently, in the Polyakov--Wiegmann identity for $S_{\rm WZW}[(g_0q)\,e^{\psi}]$, the cross term $\propto\Tr(q^{-1}\bar\partial q\,\partial\psi)$ vanishes, and $S_{\rm WZW}[e^{\psi}]=O(\psi^2)$.
\item \emph{Currents along $\kt$.} The linear corrections are
\begin{equation}
\delta J^a_z=\Tr\big(\Ad_{q}^{-1}T_a\,\partial\psi\big)~,\qquad
\delta J^a_{\bar z}=\Tr\big(T_a\,\bar\partial\psi\big)+\Tr\big(\psi\,[q^{-1}\bar\partial q,T_a]\big)~,
\end{equation}
using $\Ad_{g_0}^{-1}T_a=T_a$. Each vanishes, because $\Ad_q^{-1}T_a$, $T_a$ and $[q^{-1}\bar\partial q,T_a]$ all lie in $\kt\perp\psi$.
\item \emph{Mass matrix $\Sigma_{\kt\kt}$.} The linear correction is $\delta\Sigma_{ab}=\Tr\big(\psi\,[T_b,\Ad_q^{-1}T_a]\big)=0$ for $a,b\in\kt$, for the same reason.
\item \emph{Terms involving $A^{\m}$.} These are at least linear in $A^{\m}$. Their coefficients at $\psi=0$ are $J^{\m}$ and $\Sigma_{\kt\m}$, $\Sigma_{\m\kt}$, which vanish by the derivation of Eq.~\eqref{eq:factor}. So the $A^{\m}$ equation is solved by $A^{\m}=0$, and any variation of these coefficients in $\psi$ gives terms of order $\psi A^{\m}$, which are quadratic.
\end{itemize}
%We have also checked the vanishing of the linear variations of $J^{\kt}$ and $\Sigma_{\kt\kt}$ numerically, for $SO(3)\subset SL(3,\mathbb R)$ on a wall $\lambda_1=\lambda_2$ with random $q$, $\partial q$, $\psi$ and $\partial\psi$. 

\paragraph{Truncation is not decoupling.} The transverse fields $(\psi,A^{\m})$ interact with $q$ at quadratic order in $(\psi,A^{\m})$, so fluctuations about a $K/K$ solution do not decouple. At accidental loci some components of $A^{\m}$ are massless. The consistent-truncation statement is classical. At the quantum level, two different effects should be kept apart:
\begin{enumerate}
\item \emph{Elimination of the auxiliary gauge fields.} Where $\Sigma_{\m\m'}(g_0q)$ is invertible, $A^{\m}$ enters without derivatives, and its Gaussian integral gives $\det\Sigma_{\m\m'}(g_0q)^{-1}$ pointwise on the worldsheet. Before regularization this is ultralocal,
\begin{equation}
\det\Sigma_{\m\m'}(g_0q)^{-1}\;\longrightarrow\;\exp\Big[-\int d^2z\, \sqrt{|\gamma|} \delta^{2}(z)\log\det\Sigma_{\m\m'}(g_0q)\Big]~;
\end{equation}
after a covariant regularization it is a $q$-dependent contribution to the measure and to the dilaton coupling $\int d^2 z \sqrt{|\gamma|}\,R^{(2)}\log\det\Sigma_{\m\m'}(g_0q)$, exactly as the dilaton of the eliminated sigma model arises from $\log\det\Sigma$~\cite{Tseytlin}. It is of order $k^0$ but involves no propagating field, and it is not an ordinary loop correction. In $G/G$, the analogous factor $\det(1-\Ad_g)$ on $\g/\kt$ is the Weyl-type Jacobian that appears in the abelianization to the maximal torus~\cite{BlauThompson}.
\item \emph{Quantum corrections from propagating transverse fluctuations.} The scalars $\psi$ have kinetic terms, and their loops, together with the $\psi$--$A^{\m}$ and $\psi$--$q$ vertices, generate genuinely non-local, derivative-dependent corrections to the $q$ couplings. These are the dynamical one-loop effects, and they are suppressed by $1/k$ in the sense of the power counting below.
\end{enumerate}

\smallskip
Expanding $q=e^{i\phi^aT_a}$, the currents are $J^a_z=i\partial\phi^a+O(\phi^2)$ and $J^a_{\bar z}=i\bar\partial\phi^a+O(\phi^2)$, and the mass matrix is $\Sigma_{ab}=f_{abc}\phi^c+O(\phi^2)$ for $a,b,c\in\kt$. Substituting in Eq.~\eqref{eq:action} and integrating by parts on a closed worldsheet,
\begin{equation}
S^{(1)}=\frac{ik}{2\pi}\int d^2z\,\Big[A^a_z\bar\partial\phi^a-A^a_{\bar z}\partial\phi^a+if_{abc}\,\phi^c A^a_{\bar z}A^b_z\Big]
=\frac{ik}{2\pi}\int d^2z\;\phi_a F^a_{z\bar z}~,
\label{eq:BFassembly}
\end{equation}
with $F$ as in Eq.~\eqref{eq:F}. This is a BF theory valued in $\kt$, invariant under the residual $K$ gauge symmetry (Appendix~\ref{app:gauge}). We call $\dim\kt$ the \emph{BF rank}. 

\paragraph{Power counting.} The level multiplies the whole action, $S=k\,S_0[g,A]$, so $1/k$ plays the role of $\hbar$, and about a nondegenerate saddle the canonical rescaling of all fluctuations by $1/\sqrt{k}$ organizes the loop expansion, as $U=e^{i\pi^aT_a/F_\pi}$ does in chiral perturbation theory with $F_\pi\leftrightarrow\sqrt{k}$. This is a statement about \emph{quantum} fluctuations; it is distinct from the expansion in the classical displacement from the degeneracy locus used above, which is not tied to $k$. A fluctuation of canonical size $O(1)$ corresponds to a displacement of order $1/\sqrt{k}$ in group coordinates, that is, to a string-scale neighbourhood of the locus. The counting applies differently to the two sectors:
\begin{itemize}
\item \emph{Transverse sector.} The transverse scalars $\psi$ have kinetic terms of order $k$, and the transverse gauge fields $A^{\m}$ with invertible $\Sigma_{\m\m'}(g_0)$ are auxiliary with mass term of order $k$. After canonical rescaling, a vertex with $n$ fluctuation fields is of order $k^{1-n/2}$, loops of $\psi$ are suppressed by powers of $1/k$. The Gaussian integral over $A^{\m}$ is also $O(k^0)$, but it is a local measure and dilaton factor, $\log\det\Sigma_{\m\m'}(g_0q)$, rather than a propagating loop (see the distinction above).
\item \emph{Stabilizer sector.} Here the rescaling does not define a semiclassical expansion. First, $A^{\kt}$ is not auxiliary: $\Sigma_{\kt\kt}(g_0)=0$, and $A^{\kt}$ enters at quadratic order only through the BF pairing with $\phi$. Since the BF term is invariant under $\phi\to\lambda\phi$, $A\to A/\lambda$ combined with the corresponding rescaling of the cubic term, how the factor $k$ is split between $\phi$ and $A$ is a convention; in particular, the non-abelian quadratic term of $F$ is not suppressed by any power of $k$ in an invariant sense. Second, the sector carries no local degrees of freedom: in the abelian case integrating out $A$ sets $d\phi=0$, so the kinetic term does not propagate, and the only $\phi$ modes left are constants. Third, these constant modes, and on higher genus the flat holonomies, are moduli with no restoring action; they are not of size $1/\sqrt{k}$ and must be integrated exactly. For $q_0$ constant, $g_0q_0$ is another point of the stabilizer locus, so these moduli are collective coordinates along the locus, and the transverse expansion is to be performed about $g_0q_0$. For compact $K$ the exact treatment is the localization or abelianization of $K/K$~\cite{BlauThompson}, in which $k$ enters through the shifted level and the topological data, not as a perturbative suppression.
\end{itemize}
In short, $1/\sqrt{k}$ counts the coupling of the transverse fluctuations to each other and to the stabilizer variables; it does not measure the size of the non-abelian or higher-order terms within the $K/K$ sector, which is exact on the restricted field space.

Equation \eqref{eq:factor} answers what the higher orders look like within the stabilizer sector: it is not merely ``BF plus corrections'' but exactly the $K/K$ model. Its $O(\phi^2)$ terms are the kinetic term $\frac{k}{4\pi}\int\partial\phi^a\bar\partial\phi^a$, the corrections $-\tfrac12[\phi,\partial\phi]$ to the currents and the $\phi^2AA$ terms. For abelian $\kt$ the last two vanish \emph{on the stabilizer-restricted field space}: then $\Ad_q T_b=T_b$, so $\Sigma_{\kt\kt}(g_0q)\equiv0$, and the currents are exactly $i\partial\phi^a$ and $i\bar\partial\phi^a$. For abelian $\kt$, therefore,
\begin{equation}
S_{K/K}=\frac{k}{4\pi}\int d^2z\,\partial\phi^a\bar\partial\phi^a+\frac{ik}{2\pi}\int d^2z\,\phi_aF^a_{z\bar z}~,
\label{eq:abelianKK}
\end{equation}
exactly, as the stabilizer-restricted action. This statement does not extend to the full fluctuation expansion. The truncation argument above shows only that $\Sigma_{\kt\kt}$ has no term linear in the transverse fluctuations $\psi$; at $O(\psi^2)$ it does not vanish, and it produces $\psi^2A^{\kt}A^{\kt}$ terms even for abelian $\kt$. A similar result to Eq.~(\ref{eq:abelianKK}) holds for axial gauging, where the overall sign of the BF coupling is minus.  In $SU(2)/U(1)$ near the fixed points of the $U(1)$ this is the term $\tilde\theta^2A_zA_{\bar z}$, with $\tilde\theta$ the transverse distance. In the Lorentzian black hole, these are the higher-order terms of~\cite[Eq.~(35)]{Witten1991}. They belong to the coupling between the stabilizer and transverse sectors (Section~\ref{sec:BFmix}), not to the $K/K$ model. The $K/K$ model carries no local propagating degrees of freedom, by the counting of Section~\ref{sec:GG}; for compact $K$ it is the topological model of~\cite{SpiegelglasYankielowicz,BlauThompson,WittenHolomorphic,NakatsuSugawara}. The last term in Eq.~\eqref{eq:factor} has no source, so classically it sets $A^{\m}=0$ when $\Sigma_{\m\m}(g_0)$ is invertible.

\subsection{Worldsheet-dependent motion within a \texorpdfstring{$K$}~-fixed locus}\label{sec:moving}
The degeneracy locus is generally a manifold: the circle parametrized by $\phi\sim \phi +2\pi$ at $\theta=\frac{\pi}{2}$, and the curve $ab=1$ in the two-dimensional Lorentzian black hole example. Let let $g_0\in G^K$ vary while $K$ stays fixed. Differentiating $\Ad_{g_0}X=X$ gives $[j_0,\kt]=0$ for 
\begin{equation}
    j_{0,z}= \partial g_0\,g_0^{-1} ~,~  j_{0,\bar z}=g_0^{-1}\bar\partial g_0~.
\end{equation}
Since $\Sigma$ is algebraic in $g$, it is unchanged pointwise. The currents acquire background pieces, $J^a_z=\Tr(T_aj_{0,z})+\Tr(T_a\partial q\,q^{-1})$ and similarly for $J_{\bar z}$, and Eq.~\eqref{eq:factor} becomes
\begin{equation}
\begin{split}
S={}&S_{\rm WZW}[g_0]+S_{K/K}[q,A^{\kt}]+\Gamma_{\rm PW}[g_0,q]\\
&-\frac{k}{2\pi}\int d^2z\,\Big[A^a_{\bar z}\Tr(T_aj_{0,z})-A^a_z\Tr(T_aj_{0,\bar z})\Big]+\big(A^{\m}\text{ terms}\big)~,
\end{split}
\label{eq:moving}
\end{equation}
where 
\begin{equation}
    \Gamma_{\rm PW}=\frac{k}{2\pi }\int\Tr(g_0^{-1}\bar\partial g_0\,\partial q\, q^{-1})~,
\end{equation}
is the Polyakov--Wiegmann cross term. Unlike the constant case, $S_{\rm WZW}[g_0]$ no longer vanishes; it is a background term. The BF block is not deformed, and there is no $Aj_0\phi$ coupling.

Every background coupling to the $\kt$ sector involves only the $\kt$-component of $j_0$. Because $j_0$ commutes with $\kt$, this component lies in the center of $\kt$. Two consequences follow:
\begin{itemize}
\item For semisimple $\kt$, the $\kt$-component vanishes, all background couplings to the $\kt$ sector drop out, and the $K/K$ sector is exactly as for constant $g_0$.
\item For abelian factors, when the central component is exact, $j_0^{\kt}=i\,d\theta$ (for example $g_0=e^{i\theta}\bar g_0$ with $\bar g_0$ moving transversely), the background couplings are absorbed by $q\to e^{i\theta}q$, that is $\phi\to\phi+\theta$, and the sector is again topological. Otherwise $j_0^{\kt}$ acts as an external source for the BF fields.
\end{itemize}
The couplings of $j_0$ to the massive $A^{\m}$ are sources that contribute only background sigma-model terms after elimination. Motion along an $H$-orbit is pure gauge. If the stabilizer itself varies, the multiplier becomes a section of a bundle of stabilizer algebras; we leave this case for future work.

\subsection{Coupling to the remaining fluctuations}\label{sec:BFmix}
Equation \eqref{eq:factor} concerns fluctuations along $K$. For general fluctuations, the linear action decomposes schematically as
\begin{equation}
S^{(1)}=S^{(1)}_{\rm BF}+S^{(1)}_{\rm mix}+S^{(1)}_{\rm accidental}~.
\end{equation}
The BF block comes from the $\kt\kt$ data alone. No $O(\phi^0)$ term connects $A^{\kt}$ to other gauge-field components, so mixing starts linearly through $\delta\Sigma_{\kt N}$. The last term contains the first-order couplings of the accidental zero modes of Section~\ref{sec:strat}, which need not have BF form. If there are no accidental modes, $\Sigma_{\m\m'}(g_0)$ is invertible and $A^{\m}$ is integrated out algebraically and locally, giving current-current terms (two derivatives) and Schur-complement terms of order $\phi^2$ (Appendix~\ref{app:schur}). In all cases, the BF coupling of the stabilizer directions is present in the full linear action, whatever the accidental modes do. This is a statement about the action, not about dynamics: once transverse and accidental fluctuations are included, they can couple to the stabilizer variables, and we do not claim that the stabilizer degrees of freedom remain an independent topological sector.

\paragraph{Consistency checks.} At a configuration fixed by all of $H$, the whole gauged algebra contributes to the BF block. The bell and the Lorentzian black hole are abelian stabilizer examples (Section~\ref{ex:sl2}). The Euclidean cigar is an axial gauging covered by Section~\ref{sec:twisted}, but its gauge-field quadratic coefficient $\propto2\cosh^2r$ never vanishes~\cite{GinspargQuevedo}, so it is not a degeneracy example.

\paragraph{Summary of the stabilizer sector.} Three claims should be kept distinct:
\begin{itemize}
\item \emph{Exact $K/K$ structure of the stabilizer sector}, established by Eq.~\eqref{eq:factor}: on the restricted field space, the $\kt$-components form exactly a $K/K$ model, and the restriction is a consistent classical truncation.
\item \emph{Universality of the BF coupling}, established by Eq.~\eqref{eq:BFassembly} and the decomposition above: in the full fluctuation expansion, including transverse fluctuations, the $O(\phi)$ coupling of the stabilizer directions is always the BF term.
\item \emph{Dynamical decoupling} of the stabilizer variables from the rest of the theory, which is \emph{not} established in general. Transverse fluctuations interact with the stabilizer variables, starting at quadratic order in the transverse fields. Moreover, $\Sigma_{\m\m'}(g_0q)$ depends on $q$, so although $A^{\m}$ has no linear source on the restricted field space, its elimination produces a $q$-dependent local measure and dilaton factor, distinct from the dynamical corrections induced by loops of the propagating transverse fields.
\end{itemize}

\subsection{Non-abelian BF-rank enhancement in \texorpdfstring{$SL(3,\mathbb R)/SO(3)$}~}
\label{sec:nonabelian}
Consider vector gauging of $SO(3)\subset SL(3,\mathbb R)$. The target has dimension $5$ and Euclidean signature, since the Cartan decomposition $\mathfrak{sl}(3,\mathbb R)=\mathfrak{so}(3)\oplus\mathfrak p$ makes the coset directions $\mathfrak p$ definite. For the principal embedding, of index four, the induced compact level is $-4k$ in our $SL(3,\mathbb R)$ convention, and the bosonic coset central charge is 
\begin{equation}
    c=\frac{8k}{k-3}-\frac{12k}{4k-2}\to5~,
\end{equation}
at large $k$; a critical background is completed by spectator CFTs. We consider the constant element $g_0$ defined in
\begin{equation}
 g_0=\mathrm{diag}(e^{\lambda_1},e^{\lambda_2},e^{\lambda_3})~,
\end{equation}
with $\lambda_1+\lambda_2+\lambda_3=0$ to respect the unit-determinant nature of the matrix element of $SL(3,\mathbb{R})$. The $SO(3)$ generators are  %$J_{ij}=E_{ij}-E_{ji}$, with the invariant form rescaled to $\langle X,Y\rangle=-\tfrac12\Tr(XY)$ so that it is positive on $\mathfrak{so}(3)$. 
\begin{equation}
   J_{23} = \frac{1}{\sqrt{2}}\begin{pmatrix}
       0 & 0 & 0 \\
       0 & 0 & -1\\
       0 & 1 & 0
   \end{pmatrix} ~,~  J_{13} = \frac{1}{\sqrt{2}}\begin{pmatrix}
       0 & 0 & 1 \\
       0 & 0 & 0\\
       -1 & 0 & 0
   \end{pmatrix}~,~ J_{12} = \frac{1}{\sqrt{2}}\begin{pmatrix}
       0 & -1 & 0 \\
       1 & 0 & 0\\
       0 & 0 & 0
   \end{pmatrix}~.
\end{equation}
The mass matrix is diagonal, given by %with entries proportional to
\begin{equation}
 \Sigma= \begin{pmatrix}
     1-\cosh(\lambda_2-\lambda_3) & 0 & 0\\
     0 & 1-\cosh(\lambda_1-\lambda_3)& 0 \\
     0 & 0 & 1-\cosh(\lambda_1-\lambda_2)
 \end{pmatrix}~.
\label{eq:SL3SO3masses}
\end{equation}
For distinct $\lambda_i$ the stabilizer is trivial and the BF rank is zero. On a wall $\lambda_i=\lambda_j$, the generator $J_{ij}$ is unbroken and the BF rank is one. At $g_0=\mathbf 1$ the stabilizer is all of $SO(3)$, and the stabilizer sector is the $SO(3)/SO(3)$ model, with leading term the three-component non-abelian BF theory
\begin{equation}
 S_{\rm BF}=\frac{ik}{2\pi}\int d^2z\;\Tr_{\mathfrak{so}(3)}(\phi F)~,
\end{equation}
in which the quadratic term of $F$ is essential: it cannot be removed by rescaling $\phi$ and $A$. The transverse form is definite, so there are no accidental modes (Section~\ref{sec:witt}). Enhancement is not tied to the identity: in $SL(4,\mathbb R)/SO(4)$ the non-central point $g_0=\mathrm{diag}(a,a,a,a^{-3})$, $a\neq1$, is fixed by the $SO(3)$ rotating the first three coordinates and carries a rank-three non-abelian BF block. The stratification is shown in Figure~\ref{fig:degeneracy}a.

\section{Zero modes beyond the stabilizer}
\label{sec:strat}

\subsection{Accidental zero modes}\label{sec:stabilizer}\label{sec:zeromodes}
A gauge-field direction $X\in\h$ can be massless for two reasons. Either $X\in\kt$ is an unbroken symmetry, or $\Ad_{g_0}$ moves $X$ only into directions orthogonal to the gauged algebra,
\begin{equation}
 g_0Xg_0^{-1}-X=\sum_{A'}x^{A'}T_{A'},\qquad T_{A'}\in\h^{\perp}~,
\label{orthogonal}
\end{equation}
so that $\Tr\big(T_a(\Ad_{g_0}-1)X\big)=0$ for all $T_a\in\h$. We call the second kind an \emph{accidental} zero mode. Here $\Ad_{g_0}$ is not a gauge transformation; it is the linear map whose fixed points define $\kt$. In general,
\begin{equation}
\ker\Sigma(g_0)=\{X\in\h:\ P_{\h}(\Ad_{g_0}-1)X=0\}~.
\end{equation}
For an accidental mode, the displacement $Y=(\Ad_{g_0}-1)X\in\h^{\perp}$ is nonzero and null. Indeed, since $\Ad_{g_0}$ is an isometry,
\begin{equation}
\langle Y,Y\rangle=2\Tr\big(X^2-g_0Xg_0^{-1}X\big)=-2\Tr\big(X\,Y\big)=0~,
\label{eq:null}
\end{equation}
because $X\in\h$ and $Y\in\h^{\perp}$. Let $\dim\AR:=\dim\ker\Sigma(g_0)-\dim\kt$ and $\dim\AL:=\dim\ker\Sigma^T(g_0)-\dim\kt$ count the zero modes beyond the stabilizer (Appendix~\ref{app:technical} gives the quotient construction). Then
\begin{equation}
\mathrm{corank}\,\Sigma(g_0)=\dim\kt+\dim\AR ~.
\label{eq:corank}
\end{equation}

\subsection{Left and right zero modes}\label{sec:chiral}
$\Sigma$ need not be symmetric. Since $\Sigma^T(g_0)=\Sigma(g_0^{-1})$, the left kernel is characterized by $(\Ad_{g_0^{-1}}-1)X\perp\Ad_{g_0^{-1}}\h$ instead of $\perp\h$ (Appendix~\ref{app:technical}). By Eq.~\eqref{eq:EL}, the right kernel obstructs the elimination of $A_z$ and the left kernel that of $A_{\bar z}$. Both contain $\kt$, and $\dim\AR=\dim\AL$ because $\Sigma$ is square. The two kernels coincide when $\Ad_{g_0}\h=\h$, but not in general (Section~\ref{ex:chiralSL3}). Throughout, ``chiral'' refers to this asymmetry between the two worldsheet components: $A_z$ and $A_{\bar z}$ fail to be auxiliary along different directions of $\h$, and in the first-order action they multiply $\bar\partial$ and $\partial$ of different combinations of fluctuations, as in Eq.~\eqref{eq:parabolicacc}. It does not mean that the resulting theory is holomorphically factorized.

\subsection{Witt bound}\label{sec:witt}
The displacements of different accidental modes are mutually orthogonal as well as null (Appendix~\ref{app:technical}), so they span a totally isotropic subspace of $\h^{\perp}$, with respect to the restriction of $\langle\cdot,\cdot\rangle$ to $\h^{\perp}$ (the \emph{transverse form}, which is nondegenerate because the form is nondegenerate on $\g$ and $\h$). Its dimension is at most the Witt index $w(\h^{\perp})$, the maximal dimension of a totally isotropic subspace, which is $\min(n_+,n_-)$ if the transverse form has signature $(n_+,n_-)$ (Appendix~\ref{app:technical}):
\begin{equation}
\dim\AR=\dim\AL\leq w(\h^{\perp})\leq\left\lfloor\frac{\dim G-\dim H}{2}\right\rfloor~.
\label{eq:witt}
\end{equation}
In particular, a Lorentzian transverse space allows at most one accidental mode.

\subsection{Definite versus indefinite transverse form}\label{rem:definite}
Recall that the transverse form is the restriction of $\langle\cdot,\cdot\rangle$ to $\h^{\perp}$, not $\Sigma$. If it is definite, $w(\h^{\perp})=0$ and $\ker\Sigma(g_0)=\ker\Sigma^T(g_0)=\kt$ for every $g_0$: every zero mode is a stabilizer mode. This is the statement of Ginsparg and Quevedo that in the Euclidean case a degenerate quadratic form implies a fixed point~\cite{GinspargQuevedo}. It covers compact $G$, where the form is definite, and also $G/K$ with $K$ maximal compact, such as $SL(3,\mathbb R)/SO(3)$, where $\h^{\perp}=\mathfrak p$ is definite.

\begin{figure}[t]
  \centering
  \includegraphics[width=\textwidth]{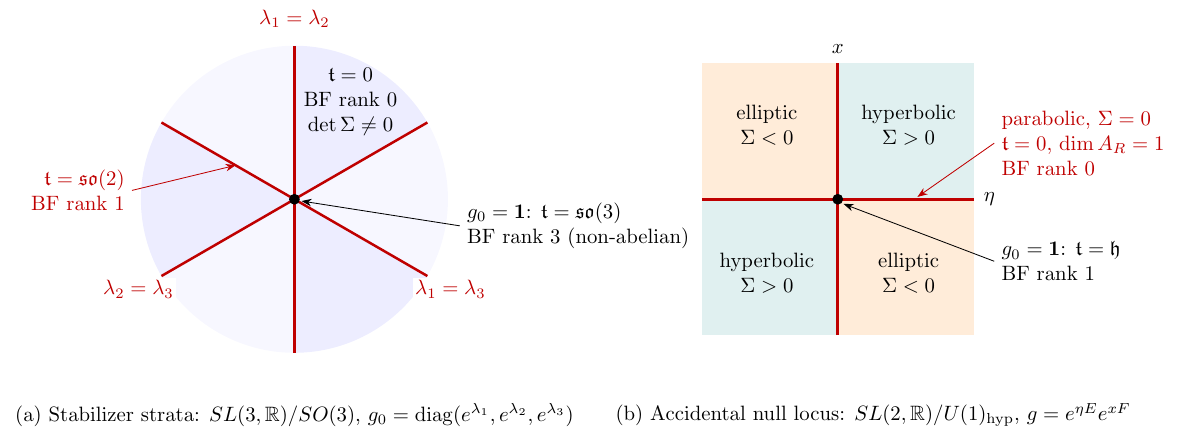}
  \caption{Examples of the degeneracy locus. (a) Stabilizer strata for $SL(3,\mathbb R)/SO(3)$ with $g_0=\mathrm{diag}(e^{\lambda_1},e^{\lambda_2},e^{\lambda_3})$: the BF rank is $0$ at generic points, $1$ on the walls $\lambda_i=\lambda_j$ and $3$ at $g_0=\mathbf 1$. (b) The hyperbolically gauged $SL(2,\mathbb R)/U(1)$ with $g=e^{\eta E}e^{xF}$, $\operatorname{tr}g=2+\eta x$ and $\Sigma=2\eta x$: the parabolic axes $\eta x=0$ form an accidental null locus with BF rank zero, separating the hyperbolic ($\Sigma>0$) and elliptic ($\Sigma<0$) classes, and meet a stabilizer point at $g_0=\mathbf 1$. The general structure is sketched in Figure~\ref{fig:schematic}.}
  \label{fig:degeneracy}
\end{figure}

The degeneracy locus is generally not isolated. Its stabilizer components are fixed-point sets of the gauge action, along which $\kt$ is preserved: if $Y$ is tangent to such a set, then $[Y,\kt]=0$ and $\delta\Sigma_{ij}=0$ for $i,j\in\kt$. Generic normal fluctuations lift the degeneracy. For a definite transverse form, degeneracy occurs only at fixed points; in compact $SU(2)_k/U(1)$, for instance, $\Sigma\propto-(x^2+y^2)$ transverse to the maximal torus. For an indefinite form, accidental loci can occur without any stabilizer. This naturally happens in cosets with noncompact factors, the setting of string cosmology (Figure~\ref{fig:degeneracy}b).

\subsection{\texorpdfstring{$SL(2,\mathbb R)/U(1)$}~: the black hole and parabolic loci}\label{ex:sl2}\label{ex:blackhole}\label{ex:parabolic}
A single model exhibits both kinds of zero mode at different points of the same degeneracy locus. Let $H=\mathrm{diag}(1,-1)$, $E=\begin{psmallmatrix}0&1\\0&0\end{psmallmatrix}$, $F=\begin{psmallmatrix}0&0\\1&0\end{psmallmatrix}$, with $\Tr(H^2)=2$, $\Tr(EF)=1$, $\Tr(E^2)=\Tr(F^2)=0$. Gauge $\h=\mathbb RT$, $T=H/\sqrt2$, by vector action.\footnote{$T$ is hyperbolic: it has positive norm and $e^{tT}$ has trace $2\cosh(t/\sqrt2)>2$. The trace criterion $|\Tr M|\lessgtr2$ classifies group elements, not the (traceless) generators.} For $g=\begin{psmallmatrix}p&q\\r&s\end{psmallmatrix}$, $ps-qr=1$,
\begin{equation}
\Sigma(g)=\tfrac12\Tr(HgHg^{-1})-1=2qr ~,
\end{equation}
so the degeneracy locus is $\{qr=0\}$. Diagonal elements, $q=r=0$, commute with $T$: they are stabilizer points with $\kt=\h$ and BF rank one. Elements with exactly one of $q,r$ nonzero have trivial stabilizer: their zero mode is accidental.

\paragraph{Black hole locus.} The Lorentzian black hole is usually written as the axial gauging $g\to hgh$~\cite{Witten1991}. For the hyperbolic generator this is equivalent to the vector gauging above. Conjugation by $w=\begin{psmallmatrix}0&1\\-1&0\end{psmallmatrix}$ sends $H\to-H$, so the field redefinition $g'=w^{-1}g$ turns $g\to hgh$ into $g'\to h^{-1}g'h$ and leaves $S_{\rm WZW}$ invariant. In the parametrization $g=\begin{psmallmatrix}a&u\\-v&b\end{psmallmatrix}$, the axial quadratic form $\Sigma_{\rm ax}=2(1-uv)=2ab$ equals $-\Sigma(w^{-1}g)$. On the standard gauge slice $a=\pm b$, the black hole singularity $uv=1$ consists of the points $a=b=0$, $g_0=\begin{psmallmatrix}0&u_0\\-u_0^{-1}&0\end{psmallmatrix}$. Under the redefinition these map to $g_0'=-\mathrm{diag}(u_0,u_0^{-1})$, which are stabilizer points. The theory is an abelian topological theory to leading order in the expansion in the amplitude~\cite[Eq.~(35)]{Witten1991}, which is the abelian case in Eq.~\eqref{eq:abelianKK}.

\paragraph{Parabolic locus.} Now take $g_0=e^{\eta E}$, $\eta\neq0$, on the same locus ($r=0$). Since $\Ad_{g_0}H=H-2\eta E$,
\begin{equation}
 (\Ad_{g_0}-1)T=-\sqrt2\,\eta E\in\h^{\perp}\setminus\{0\},\qquad \Sigma(g_0)=0~,
\end{equation}
while the centralizer of $e^{\eta E}$ is $\mathbb RE$, so $\kt=0$:
\begin{equation}
\mathrm{corank}\,\Sigma(g_0)=1,\qquad \mathrm{BF\ rank}=0,\qquad \dim\AR=\dim\AL=1~.
\end{equation}
The obstruction vector $-\sqrt2\eta E$ is null. The bound in Eq.~\eqref{eq:witt} is saturated, since $\h^{\perp}=\mathrm{span}\{E,F\}$ has signature $(1,1)$. The two kernels coincide here; genuine chiral splitting requires $\dim\h\geq2$ (Section~\ref{ex:chiralSL3}).

We use the real fluctuation $g=g_0\exp(\phi^TT+\phi^FF+\cdots)$, as stated in Section~\ref{sec:setup}: $T,E,F$ are real matrices, so $e^{i\phi^TT}\notin SL(2,\mathbb R)$ for real $\phi^T$. The Hermitian-convention formulas follow by $\phi\to-i\phi$. With this fluctuation, the gauged-current projections are
\begin{equation}
 J^T_{\bar z}=\bar\partial\phi^T+\cdots,\qquad
 J^T_z=\partial\phi^T+\sqrt2\,\eta\,\partial\phi^F+\cdots~,
\end{equation}
because $\Tr(\Ad_{g_0}^{-1}T\,F)=\sqrt2\,\eta$. Since $\Sigma(g_0)=0$, the first-order gauge coupling is
\begin{equation}
 S^{(1)}_{\rm acc}=\frac{k}{2\pi}\int d^2z\,
 \Big[A_z\bar\partial\phi^T-A_{\bar z}\,\partial\big(\phi^T+\sqrt2\,\eta\,\phi^F\big)\Big]~.
\label{eq:parabolicacc}
\end{equation}
The two chiral components couple to different multipliers, $\phi^T$ and $\phi^T+\sqrt2\eta\phi^F$, so Eq.~\eqref{eq:parabolicacc} does not assemble into BF form. Truncating to $\phi^T$ alone would produce a spurious BF term; the $\phi^F$ piece is precisely what distinguishes an accidental mode from a stabilizer mode. Equation~\eqref{eq:parabolicacc} is the gauge-field part of the linearized action: at this background the gauge orbit points along $E$, and gauge invariance is restored together with the $\phi^E$--$\phi^F$ cross term of the WZW kinetic action. Section~\ref{sec:illustrations} shows that this accidental locus produces no pole in $G+B$.

\paragraph{Lesson.} The black hole and parabolic points lie on the same degeneracy locus $\{qr=0\}$, with the same corank, yet their worldsheet descriptions differ qualitatively: a topological $U(1)/U(1)$ sector at the former, a chiral first-order coupling that is not of BF form at the latter. A vanishing gauge-field mass does not by itself signal the emergence of topological (BF) structure; what matters is whether the zero mode comes from an unbroken gauge symmetry.

\subsection{A chiral accidental sector in \texorpdfstring{$SL(3,\mathbb R)$}~}
\label{ex:chiralSL3}
Gauge the Cartan subalgebra of $SL(3,\mathbb R)$,
\begin{equation}
 T_1=\tfrac{1}{\sqrt2}\,\mathrm{diag}(1,-1,0)~,\qquad
 T_2=\tfrac{1}{\sqrt6}\,\mathrm{diag}(1,1,-2)~.
\end{equation}
The coset has dimension $6$, signature $(3,3)$, and central charge $c=\frac{8k}{k-3}-2$. At
\begin{equation}
 g_0=(1+E_{12})(1+E_{23})(1+E_{31})
 =\begin{pmatrix}2&1&1\\1&1&1\\1&0&1\end{pmatrix}~,
\end{equation}
where $E_{ij}$ is the elementary matrix with a single entry $1$ in row $i$, column $j$,
the mass matrix of the gauge fields is given by
\begin{equation}
\Sigma(g_0)=\begin{pmatrix}1&\sqrt3\\0&0\end{pmatrix}~.
\end{equation}
One can check that any traceless, $3\times 3$ diagonal matrix that commutes with $g_0$ has to vanish. As a result, the stabilizer is trivial. The two kernels are nevertheless different:
\begin{equation}
 \ker\Sigma=\mathbb R\,(-\sqrt3\,T_1+T_2)~,\qquad
 \ker\Sigma^T=\mathbb R\,T_2~,
\label{eq:chiralSL3kernels}
\end{equation}
with nonzero null obstruction vectors $Y_R=(\Ad_{g_0}-1)(-\sqrt3T_1+T_2)$ and $Y_L=(\Ad_{g_0^{-1}}-1)T_2$ (Appendix~\ref{app:chiralSL3}). The two chiral components of the gauge field thus fail to be auxiliary along different directions, although their nullities are equal.

\section{Asymmetric gaugings}
\label{sec:twisted}

\subsection{General anomaly-free asymmetric gauging}
To set up basics about asymmetrically gauged WZW models~\cite{BarsSfetsos} (reviews include~\cite{Quella:2002fk,DeiMartinec2024}), we let $\ell,r:\h\to\g$ be injective Lie-algebra homomorphisms and gauge $g\to h_L^{-1}gh_R$ with $h_L=e^{\ell(X)}$, $h_R=e^{r(X)}$. Anomaly cancellation requires
\begin{equation}
\langle\ell X,\ell Y\rangle=\langle rX,rY\rangle\qquad\forall X,Y\in\h ~,
\label{eq:anomaly}
\end{equation}
and we assume this form is nondegenerate on $\h$. With $\ell_a=\ell(e_a)$ and $r_a=r(e_a)$ for an orthonormal basis $e_a$, the action is~\cite{Bars:1991pt}
\begin{equation}
S=S_{\rm WZW}[g]-\frac{k}{2\pi}\int d^2z\,\Big[A^a_{\bar z}\Tr(\ell_a\,\partial g\,g^{-1})-A^a_z\Tr(r_a\,g^{-1}\bar\partial g)+A^a_{\bar z}\,\Sigma_{ab}(g)\,A^b_z\Big]~,
\end{equation}
where the mass matrix of the gauge fields is
\begin{equation}
\Sigma_{ab}(g)=\Tr\big(\ell_a\,g\,r_b\,g^{-1}\big)-\Tr(\ell_a\ell_b)~.
\end{equation}
Vector gauging is recovered for $\ell=r$, and, for abelian $\h$, axial gauging is recovered for $\ell=-r$. A gauge transformation fixes $g_0$ when $\ell(X)g_0=g_0r(X)$, which defines the \emph{twisted stabilizer}
\begin{equation}
\kt_{g_0}=\{X\in\h:\ \Ad_{g_0}r(X)=\ell(X)\}~.
\label{eq:twistedstab}
\end{equation}
It is a subalgebra, as the equalizer of the two homomorphisms $\Ad_{g_0}\circ r$ and $\ell$.

\paragraph{Classification.} All results of Sections~\ref{sec:main} and~\ref{sec:strat} carry over:
\begin{enumerate}
\item[(a)] \emph{Kernels.} $X\in\ker\Sigma(g_0)$ if and only if $X\in \kt_{g_0}$, or  $Y_R:=\Ad_{g_0}r(X)-\ell X\neq 0$ and $Y_R\perp\ell(\h)$. Using Eq.~\eqref{eq:anomaly}, the norm squared of $Y_R$ vanishes:
\begin{equation}
\langle Y_R,Y_R\rangle=2\langle\ell (X),\ell (X)\rangle-2\langle\Ad_{g_0}r(X),\ell (X)\rangle=-2\langle Y_R,\ell (X)\rangle=0 ~.
\end{equation}
So $\kt_{g_0}\subset\ker\Sigma$, accidental modes have nonzero null displacements in $\ell(\h)^{\perp}$, and the polarization argument of Appendix~\ref{app:technical} gives $\dim\AR=\dim\AL\leq w(\ell(\h)^{\perp})$. The left kernel is characterized in the same way by $Y_L=\Ad_{g_0}^{-1}\ell (X)-r(X)\perp r(\h)$, and $\ell(\h)^{\perp}$, $r(\h)^{\perp}$ have the same signature.
\item[(b)] \emph{BF block.} For $a\in\kt_{g_0}$ we have $\Ad_{g_0}^{-1}\ell_a=r_a$. For uniformity with Section~\ref{sec:BF} we write the expansion in the Hermitian convention; for real-form generators, as in the Nappi--Witten gauging below, one replaces $i\phi^a\to\phi^a$ (Section~\ref{sec:setup}), so that $g$ stays in the real group. Expanding
\begin{equation}
 g=g_0e^{i\phi^ar_a} ~,
\end{equation}
in small $\phi^a$ gives 
\begin{equation}
 \Tr(\ell_a\partial g\,g^{-1})= i\partial\phi^a +O(\phi^2)~,~ \Tr(r_ag^{-1}\bar\partial g)= i\bar\partial\phi^a+O(\phi^2)~, 
\end{equation}
and 
\begin{equation}
    \Sigma_{ab}= f_{abc}\phi^c+O(\phi^2)~,
\end{equation}
for $a,b,c\in\kt_{g_0}$, with the structure constants of $\h$. Consequently, the assembly in Eq.~\eqref{eq:BFassembly} goes through unchanged:
\begin{equation}
S^{(1)}=\frac{ik}{2\pi}\int d^2z\,\Tr_{\kt_{g_0}}\big(\phi F_{z\bar z}\big)~.
\end{equation}
\item[(c)] \emph{$K/K$ structure.} On the restricted field space $g=g_0q$, $q\in K_R:=\exp r(\kt_{g_0})$, the stabilizer sector is exactly a $K_R/K_R$ model, decoupled from $A^{\m}$ at the classical level. The derivation is given below.
\end{enumerate}

\paragraph{Exact \texorpdfstring{$K/K$}~ structure for asymmetric gaugings.} We now derive (c), checking each coupling between the stabilizer and its complement explicitly. Equip $\h$ with the pulled-back form $\langle X,Y\rangle_{\h}:=\langle\ell X,\ell Y\rangle=\langle rX,rY\rangle$, which is $\mathrm{ad}_{\h}$-invariant because $\ell$ and $r$ are homomorphisms. Assume, as in the vector case, that it is nondegenerate on $\kt:=\kt_{g_0}$, and write $\h=\kt\oplus\m$ with $\m=\kt^{\perp_{\h}}$. Choose the orthonormal basis $e_a$ adapted to this splitting. Let $g_0$ be constant and $q=e^{r(Y)}$ with $Y\in\kt$.

Three facts are used:
\begin{enumerate}
\item[(i)] \emph{Intertwining.} $\Ad_{g_0}r(X)=\ell(X)$ for $X\in\kt$, by Eq.~\eqref{eq:twistedstab}.

\item[(ii)] \emph{Equivariance.} Since $r$ is a homomorphism, $q\,r(X)\,q^{-1}=e^{\mathrm{ad}_{r(Y)}}r(X)=r(\kappa X)$ with $\kappa:=e^{\mathrm{ad}_Y}$ acting on $\h$. In a matrix realization of $\h$ (for instance $r(\h)$ itself, since $r$ is injective), $\kappa X=e^{Y}Xe^{-Y}$.
\item[(iii)] \emph{Preservation.} Because $Y\in\kt$ and $\kt$ is a subalgebra, $\kappa$ preserves $\kt$. Being an isometry of $\langle\cdot,\cdot\rangle_{\h}$, it also preserves $\m$.
\end{enumerate}

\emph{WZW term.} For constant $g_0$ the Polyakov--Wiegmann cross term vanishes, and $S_{\rm WZW}[g_0]=0$, so $S_{\rm WZW}[g_0q]=S_{\rm WZW}[q]$, at the level induced on $K_R$.

\emph{Currents.} Since $q(z,\bar z)\in K_R=\exp r(\kt)$, its Maurer--Cartan forms lie in $r(\kt)$; define $Z,\bar Z\in\kt$ by
\begin{equation}
\partial q\,q^{-1}=r(Z),\qquad q^{-1}\bar\partial q=r(\bar Z)~.
\end{equation}
In the non-abelian case $Z\neq\partial Y$, and $\bar Z$ differs from $Z$ in general.

\emph{Left currents.} $J^a_z=\langle\ell_a,\Ad_{g_0}(\partial q\,q^{-1})\rangle=\langle\ell_a,\Ad_{g_0}r(Z)\rangle$. By (i), $\Ad_{g_0}r(Z)=\ell(Z)$, and by the anomaly condition Eq.~\eqref{eq:anomaly}, $\langle\ell_a,\ell(Z)\rangle=\langle e_a,Z\rangle_{\h}=\langle r_a,r(Z)\rangle$, so
\begin{equation}
J^a_z=\langle e_a,Z\rangle_{\h}=\begin{cases}\langle r_a,\partial q\,q^{-1}\rangle, & a\in\kt~,\\ 0, & a\in\m~.\end{cases}
\end{equation}

\emph{Right currents.} Directly, $J^a_{\bar z}=\langle r_a,q^{-1}\bar\partial q\rangle=\langle r_a,r(\bar Z)\rangle$, so
\begin{equation}
J^a_{\bar{z}}=\langle e_a,\bar Z\rangle_{\h}=\begin{cases}\langle r_a,q^{-1}\bar\partial q\rangle & a\in\kt~,\\ 0, & a\in\m~.\end{cases}
\end{equation}

\emph{Mass matrix.} By (ii), 
\begin{equation}
\Sigma_{ab}(g_0q)=\langle\ell_a,\Ad_{g_0}r(\kappa e_b)\rangle-\langle e_a,e_b\rangle_{\h}~.    
\end{equation}
Consider the blocks in turn:
\begin{itemize}
\item $b\in\kt$: then $\kappa e_b\in\kt$ by (iii), so (i) gives $\Sigma_{ab}=\langle e_a,(\kappa-1)e_b\rangle_{\h}$.
 \begin{itemize}
 \item For $a\in\kt$ this is $\langle r_a,(\Ad_q-1)r_b\rangle$, the $K_R/K_R$ mass matrix.
 \item For $a\in\m$ it vanishes, since $(\kappa-1)e_b\in\kt\perp\m$.
 \end{itemize}
\item $a\in\kt$, $b\in\m$: by (i), $\Ad_{g_0}^{-1}\ell_a=r_a$, so $\Sigma_{ab}=\langle r_a,r(\kappa e_b)\rangle-\langle e_a,e_b\rangle_{\h}=\langle e_a,\kappa e_b\rangle_{\h}-0$. This vanishes because $\kappa e_b\in\m$ by (iii).
\item $a,b\in\m$: $\Sigma_{\m\m}(g_0q)$ is not simplified and depends on $q$ in general.
\end{itemize}

\emph{Result.} The mixed blocks $\Sigma_{\kt\m}$ and $\Sigma_{\m\kt}$ vanish identically on the restricted field space, and so do the currents along $\m$. Therefore
\begin{equation}
S[g_0q,A]=S_{K_R/K_R}[q,A^{\kt}]-\frac{k}{2\pi}\int d^2z\,A^{\m}_{\bar z}\,\Sigma_{\m\m'}(g_0q)\,A^{\m'}_z ~,
\label{eq:factortwisted}
\end{equation}
where $S_{K_R/K_R}$ is vector-gauged, with both currents built from $r_a$. Consistently, the residual gauge transformations $h_L=e^{\ell(X)}$, $h_R=e^{r(X)}$ with $X\in\kt$ act by conjugation on $q$: since $e^{-\ell(X)}g_0=g_0\,e^{-r(X)}$ by (i), we have $g_0q\to g_0\,e^{-r(X)}q\,e^{r(X)}$. Equivalently, by (i), $e^{\ell(Y)}g_0=g_0\,e^{r(Y)}$, so $g_0K_R=K_Lg_0$ with $K_L:=\exp\ell(\kt_{g_0})$. The same restricted field space can therefore be parametrized as $\xi g_0$, $\xi=g_0qg_0^{-1}\in K_L$, and Eq.~\eqref{eq:factortwisted} can be written as a $K_L/K_L$ model in $\xi$, with both currents built from $\ell_a$. This is a change of variables, not an additional sector.

\paragraph{Consistent truncation.} As in the vector case, the restriction $g\in g_0K_R$, $A^{\m}=0$ is a consistent classical truncation. Every solution of the $K_R/K_R$ model solves the full asymmetrically gauged equations of motion.

The proof repeats the transverse-variation argument of Section~\ref{sec:BF} with $g=g_0\,q\,e^{\psi}$, $\psi\perp r(\kt_{g_0})$, using facts (i)--(iii) above.
\begin{itemize}
\item \emph{WZW variation.}
\begin{equation}
\delta S_{\rm WZW}=\frac{k}{2\pi}\int d^2z\,\Tr\big(\psi\,\partial(q^{-1}\bar\partial q)\big)+O(\psi^2)~,
\end{equation}
which vanishes because $q^{-1}\bar\partial q\in r(\kt_{g_0})$, and hence its derivative, is orthogonal to $\psi$.
\item \emph{Currents.} Using (i), $\Ad_{g_0}^{-1}\ell_a=r_a$ for $a\in\kt$, and
\begin{equation}
\begin{split}
 \delta J_z ^a &= \Tr\big(\Ad_{q}^{-1} r_a\, \partial \psi \big)+O(\psi^2)~,\\
 \delta J_{\bar{z}} ^a & = \Tr \big( r_a\, \bar{\partial} \psi\big)+\Tr\big(\psi\,[q^{-1}\bar\partial q,r_a]\big)+O(\psi^2)~.
\end{split}
\end{equation}
\item \emph{Mass matrix.}
\begin{equation}
    \delta \Sigma_{ab} = \Tr\big( \psi\, [r_b , \Ad_{q}^{-1}r_a] \big)+O(\psi^2)~,\qquad a,b\in\kt~. 
\end{equation}
\end{itemize}
Each linear term vanishes, because $\Ad_q^{-1}r_a$, $r_a$, $[q^{-1}\bar\partial q,r_a]$ and $[r_b,\Ad_q^{-1}r_a]$ all lie in the subalgebra $r(\kt_{g_0})$, which is preserved by $\Ad_q$ and orthogonal to $\psi$. The form is nondegenerate on $r(\kt_{g_0})$ because, by Eq.~\eqref{eq:anomaly}, it agrees there with the form assumed nondegenerate on $\kt_{g_0}$.
The $A^{\m}$ equation is solved by $A^{\m}=0$, because $\Sigma_{\kt\m}$, $\Sigma_{\m\kt}$ and the $\m$-currents vanish on the restricted field space, as shown above. Hence the full statement of Section~\ref{sec:BF}, exact $K/K$ structure plus consistent classical truncation, holds for every anomaly-free gauging satisfying the nondegeneracy assumptions. For Nappi--Witten, this means that solutions of the abelian $K_R/K_R$ model at the big bang lift to solutions of the full model.

The vector-gauged result of Eq.~\eqref{eq:factor} is the special case $\ell=r$, where (i) reduces to $[g_0,K]=0$. The caveats of Section~\ref{sec:BF} apply unchanged:
\begin{itemize}
\item \eqref{eq:factortwisted} holds only on the restricted field space;
\item transverse fluctuations $(\psi,A^{\m})$ couple to $q$ at quadratic order in $(\psi,A^{\m})$;
\item eliminating $A^{\m}$ gives a local measure and dilaton factor that depends on $q$ through $\det\Sigma_{\m\m'}(g_0q)$; loops of the propagating transverse fields give separate dynamical corrections.
\end{itemize}

\subsection{Special cases}
\paragraph{Automorphism-twisted gaugings.} For $\ell=\tau\circ r$, with $\tau$ an automorphism of $\g$ preserving the form and $\h$, the condition in Eq.~\eqref{eq:twistedstab} reads $\Ad_{g_0}X=\tau(X)$, and $U=\tau^{-1}\Ad_{g_0}$ is an isometry playing the role of $\Ad_{g_0}$.

\paragraph{Axial gaugings.} Axial gauging $g\to hgh$ is $\ell=-r$. Because $X\mapsto-X$ is a Lie-algebra homomorphism only for abelian $\h$, axial gauging exists only for abelian $\h$; for non-abelian $\h$, $g\to hgh$ is not a group action. The stabilizer condition becomes $\{g_0,T\}=0$, accidental modes satisfy $g_0Tg_0^{-1}+T\in\h^{\perp}$, and the BF block is abelian. For $SL(2,\mathbb R)$, the elliptic and hyperbolic axial gaugings are related to vector gaugings by the reflections $\mathrm{diag}(1,-1)$ and $w$, respectively (Section~\ref{ex:sl2}).

\paragraph{Nappi--Witten.} The gauging in Eq.~\eqref{eq:NWgauge} below exchanges the two factors: $\epsilon$ acts on the left of $g_1$ and on the right of $g_2$, and $\tilde\epsilon$ the other way round. It is not automorphism-twisted, but it is covered by Eq.~\eqref{eq:twistedstab}. At $\alpha=0$, $\delta g=-\ell(X)g+g\,r(X)$ with
\begin{equation}
\ell(\epsilon,\tilde\epsilon)=\big(-\epsilon\sigma_3,\,-i\tilde\epsilon\sigma_2\big),\qquad
r(\epsilon,\tilde\epsilon)=\big(\tilde\epsilon\sigma_3,\,i\epsilon\sigma_2\big)~.
\end{equation}
At the big bang, $g_0=(\mathbf 1,e^{i\rho\sigma_2})$ and Eq.~\eqref{eq:twistedstab} gives $\tilde\epsilon=-\epsilon$. The twisted stabilizer is one-dimensional and acts identically on both sides, $\ell(X)=r(X)=(-\sigma_3,i\sigma_2)$, which is non-null for the level-weighted form. The BF rank is one, in agreement with the explicit expansion of Eq.~\eqref{eq:NWBFscalar}, where the constraints $A_{\bar z}=-\tilde A_{\bar z}$, $\tilde A_z=-A_z$ project onto exactly this direction.

\section{The \texorpdfstring{$G/G$}~ limit}
\label{sec:GG}
In the $G/G$ model the full theory is topological, so our local analysis must find no ordinary sigma-model region anywhere. Let $G$ be compact, connected and semisimple, with $H=G$, so that $\h^{\perp}=0$.

\paragraph{No accidental modes.} For every $g_0$, $\ker\Sigma(g_0)=\ker\Sigma^T(g_0)=\ker(\Ad_{g_0}-1)=\kt$, so all zero modes are stabilizer modes and $\mathrm{corank}\,\Sigma(g_0)=\dim\kt\geq\mathrm{rank}\,\g$. Accidental modes could arise only in gauged WZW models with $H$ a proper subset of $G$, which is not the case here. 

\paragraph{Elimination fails everywhere.} Every $g_0$ lies in a maximal torus fixed pointwise by $\Ad_{g_0}$, so $\det\Sigma(g)=0$ for all $g$, and no sigma model arises by elimination at any point. This concerns the elimination procedure, not the quotient: the conjugation quotient has regular regions. By Eq.~\eqref{eq:factor}, the stabilizer sector at $g_0$ is the centralizer model $Z(g_0)/Z(g_0)$, a $G/G$ model nested inside $G/G$.

\paragraph{Transverse fluctuations are pure gauge.} With $\m=\kt^{\perp}$, the condition $\phi^{\m}=0$ is an admissible local gauge slice (Appendix~\ref{app:technical}). On it the linear action is the BF block valued in $\kt$, plus the Gaussian term $\Sigma_{\m\m'}A^{\m}A^{\m'}$ with no source. There are no local propagating degrees of freedom.

\paragraph{Strata.} At regular $g_0$, $\dim\kt=\mathrm{rank}\,\g$ and the BF block is abelian, of rank $\mathrm{rank}\,\g$. On the lower-dimensional sets of non-regular elements the BF rank jumps to $\dim\kt$, and at central $g_0$ one recovers the full $\g$-valued BF theory.

\paragraph{Local versus global.} This is local, semiclassical structure. That $G/G$ is the Verlinde TFT is a global result obtained by BRST and localization methods~\cite{SpiegelglasYankielowicz,BlauThompson,WittenHolomorphic,NakatsuSugawara}. In the analysis of~\cite{MooreRabinoviciSingh}, $H=G$ is precisely the case where the topological factor is the entire theory. The abelian BF block on regular elements is the local counterpart of the abelianization of $G/G$ to the maximal torus underlying the Verlinde formula. The limit also separates two notions: $\det\Sigma\equiv0$ does not mean the target is singular everywhere, only that the auxiliary-field description is. Had an accidental sector or an invertible-$\Sigma$ region appeared anywhere, the local analysis would have contradicted the topological nature of the model.

\section{Beyond leading order: the scalar and its elimination}
\label{sec:locality}

\subsection{The stabilizer sector at higher order}
At order $\phi^2$ the stabilizer action contains the kinetic term $\partial\phi\bar\partial\phi$, the couplings $A\phi\partial\phi$ from $-\tfrac12[\phi,\partial\phi]$ in the currents, and $\phi^2AA$ from $\Sigma$. These terms are as important as the BF coupling in any derivative counting, so the BF block is not the ``lowest-derivative'' term. Equation \eqref{eq:factor} settles their role on the stabilizer-restricted field space: all of them belong to the $K/K$ model, and for abelian $\kt$ only the kinetic term survives there, see Eq.~\eqref{eq:abelianKK}. In the full expansion, transverse fluctuations add further terms even for abelian $\kt$, such as the $\tilde\theta^2A_zA_{\bar z}$ term of the bell (Section~\ref{sec:BF}); these are couplings between the stabilizer and transverse sectors. The statement is therefore not that higher orders are small, but that the stabilizer sector is exactly a theory without local degrees of freedom whose $O(\phi)$ term is BF. Its coupling to transverse fluctuations is a separate question (Section~\ref{sec:BFmix}).

The two ways of solving the abelian theory described by Eq.~\eqref{eq:abelianKK} make this explicit. Integrating out $A$ imposes $d\phi=0$ (non-abelian: $D_A\phi=0$ at leading order), so the scalar is locally constant and its kinetic term does not propagate. Integrating out $\phi$ instead gives a non-local action for $A$.

\subsection{Eliminating a propagating scalar}
For a field $\Psi$ with
\begin{equation}
S[\Psi]=S_0+\frac12\int d^2x\,\Psi\,\mathcal K_\Psi\Psi+\int d^2x\,\mathcal J\,\Psi~,
\end{equation}
Gaussian elimination gives
\begin{equation}
S_{\rm eff}=S_0-\frac12\int d^2x\,d^2y\,\mathcal J(x)\,\mathcal K_\Psi^{-1}(x,y)\,\mathcal J(y)~.
\end{equation}
If $\mathcal K_\Psi$ is algebraic, as for $\Psi=A$ when $\det\Sigma\neq0$, the result is local. If it is differential, as for the multiplier with its kinetic term of the scalar stabilizers $\phi^a$, the result is non-local. The two cases are different representations of the same system, not different universality classes.

\subsection{Review of the Nappi--Witten closed Universe}
\begin{figure}
    \centering
    \includegraphics[scale=0.5]{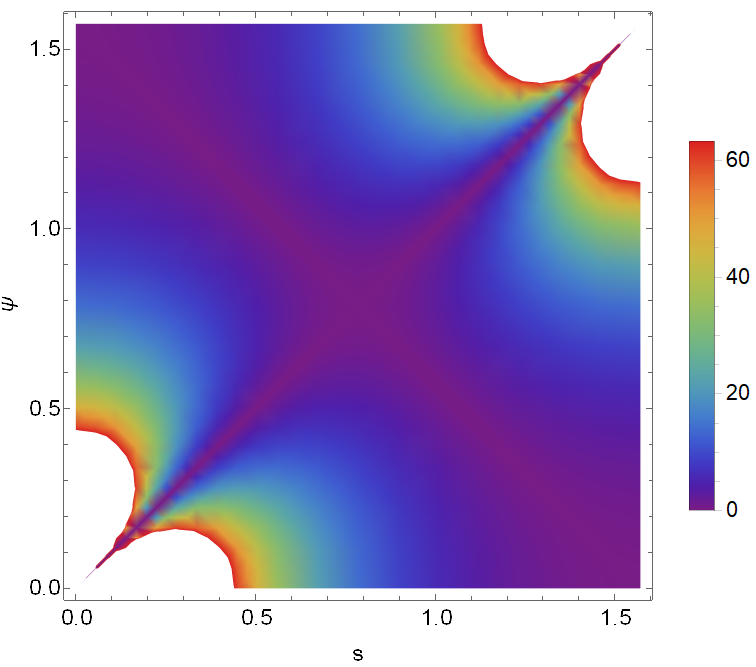}
    \caption{$k|R|$ for the Nappi--Witten background as a function of $s,\psi\in(0,\frac{\pi}{2})$; the colour scale is clipped at $k|R|=60$, and the white regions exceed it. The Ricci scalar vanishes on the diagonal $s=\psi$ and on the anti-diagonal $s=\frac{\pi}{2}-\psi$, where $\cos4s=\cos4\psi$. Near the big bang $\psi=s=0$ and the big crunch $\psi=s=\frac{\pi}{2}$, where $\det\Sigma=0$, it diverges along generic directions of approach but not along the diagonal. The dilaton diverges along every approach, so both points remain strong-coupling singularities.}
    \label{fig:curvNW}
\end{figure}

The Nappi--Witten model~\cite{NappiWitten} belongs to the class of time-dependent string backgrounds used to probe cosmological singularities~\cite{Berkooz:2002je,Cornalba:2003kd}. It starts from $SL(2,\mathbb R)_k\times SU(2)_{k'}$; Weyl-anomaly cancellation at large level fixes the levels to equal magnitude, written $k'=k$ with the sign of the noncompact form included. With
\begin{align}
     g_1 = e^{i \sigma_2  \psi}~,\qquad
     g_2 = e^{i\frac{1}{2}(\rho + \lambda) \sigma_2} e^{is \sigma_3} e^{i\frac{1}{2} (\rho-\lambda) \sigma_2}~,\qquad
\psi,s \in \Big[0,\frac{\pi}{2}\Big],\quad \rho,\lambda \in [0,2\pi)~,
\end{align}
the asymmetric gauging is
\begin{equation}
\begin{aligned}
 \delta g_1&=\epsilon\,\sigma_3 g_1+\big(\tilde\epsilon\cos\alpha+\epsilon\sin\alpha\big)g_1\sigma_3~,\\
 \delta g_2&=i\tilde\epsilon\,\sigma_2 g_2+i\big(-\tilde\epsilon\sin\alpha+\epsilon\cos\alpha\big)g_2\sigma_2~,
\end{aligned}
\label{eq:NWgauge}
\end{equation}
and we set $\alpha=0$. The action is
\begin{equation}
\label{S4th}
\begin{aligned}
S &= \frac{k}{2\pi} \int d^2 z \Big(- \partial \psi \bar{\partial}\psi +\partial s \bar{\partial }s+\cos^2 s\, \partial \rho \bar{\partial} \rho + \sin^2 s\, \partial \lambda \bar{\partial} \lambda\\
&\hspace{6em}-\tfrac{1}{2}\cos(2s) (\partial \rho \bar{\partial}\lambda - \partial \lambda \bar{\partial}\rho) \Big)\\
&\quad+\frac{k}{\pi} \int d^2z\Big(\tilde{A}_z (\cos^2 s\, \bar{\partial}\rho+\sin^2s\, \bar{\partial}\lambda)+A_{\bar z} (\cos^2s\, \partial\rho-\sin^2s\, \partial\lambda)\Big)\\
&\quad+\frac{k}{\pi}\int d^2z\,\Big(\cos(2\psi) A_z\tilde A_{\bar z}+\cos(2s)\tilde A_z A_{\bar z}+ A_zA_{\bar z}+\tilde A_z\tilde A_{\bar z}\Big)~.
\end{aligned}
\end{equation}
Eliminating the gauge fields away from the singular loci gives
\begin{equation}
\begin{aligned}
 A_z&=\frac{\sin^2s\,\partial\lambda-\cos^2s\,\partial\rho}{1-\cos(2s)\cos(2\psi)}~,&\qquad
 A_{\bar z}&=\cos(2\psi)\frac{\sin^2s\,\bar\partial\lambda+\cos^2s\,\bar\partial\rho}{1-\cos(2s)\cos(2\psi)}~,\\
 \tilde A_z&=-\cos(2\psi)\frac{\sin^2s\,\partial\lambda-\cos^2s\,\partial\rho}{1-\cos(2s)\cos(2\psi)}~,&\qquad
 \tilde A_{\bar z}&=-\frac{\sin^2s\,\bar\partial\lambda+\cos^2s\,\bar\partial\rho}{1-\cos(2s)\cos(2\psi)}~,
\end{aligned}
\end{equation}
and the background
\begin{equation}
\begin{aligned}
\frac{1}{k}ds^2&=-d\psi^2+ds^2+\frac{2\cos^2s\cos^2\psi\,d\rho^2+2\sin^2s\sin^2\psi\,d\lambda^2}{1-\cos(2\psi)\cos(2s)}~,\\
B&=\frac{k}{2}\frac{\cos(2\psi)-\cos(2s)}{1-\cos(2\psi)\cos(2s)}\,d\rho\wedge d\lambda~,\qquad
e^{2\Phi}=\frac{e^{2\Phi_0}}{1-\cos(2\psi)\cos(2s)}~,
\end{aligned}
\end{equation}
where the dilaton solves the supergravity equations at large level. The string-frame Ricci scalar is
\begin{equation}
R=\frac{7(\cos(4s)-\cos(4\psi))}{k\big(1-\cos(2s)\cos(2\psi)\big)^2}~.
\end{equation}
At the big bang $\psi=s=0$ and the big crunch $\psi=s=\pi/2$, the metric and dilaton are singular, and $\det\Sigma\propto1-\cos(2s)\cos(2\psi)$ vanishes. Near the big bang the curvature is direction-dependent,
\begin{equation}
R\sim\frac{14}{k}\frac{\psi^2-s^2}{(\psi^2+s^2)^2}~,\qquad (s,\psi\to0)~,
\end{equation}
vanishing along $s=\psi$ but diverging along generic approaches (Figure~\ref{fig:curvNW}). Away from the singular points, $R$ also vanishes on the anti-diagonal $s=\frac{\pi}{2}-\psi$.

\subsection{Near-big-bang expansion}
Expanding the action (\ref{S4th}) about $s=\psi=0$ leads to the expression
\begin{equation}
S=\frac{k}{\pi}\int d^2z\,\Big[\frac12\partial\rho\bar\partial\rho
-\rho\bar\partial\tilde A_z-\rho\partial A_{\bar z}
+A_z\tilde A_{\bar z}+\tilde A_zA_{\bar z}+A_zA_{\bar z}+\tilde A_z\tilde A_{\bar z}\Big]+O(s^2,\psi^2)~.
\end{equation}
The $A_z$ and $\tilde A_{\bar z}$ equations give $A_{\bar z}=-\tilde A_{\bar z}$ and $\tilde A_z=-A_z$, which project onto the twisted stabilizer of Section~\ref{sec:twisted}. What remains is
\begin{equation}
S=\frac{k}{\pi}\int d^2z\,\Big[\tfrac12\partial\rho\,\bar\partial\rho-\rho F_{z\bar z}\Big]~,
\label{eq:NWBFscalar}
\end{equation}
Locally and classically, this has the structure of the abelian $K/K$ action in Eq.~\eqref{eq:abelianKK}: a scalar with a kinetic term coupled to $F$ through a BF term, written in the real normalization of this parametrization. This is the stabilizer-restricted action, as in Eq.~\eqref{eq:abelianKK}: at $s=\psi=0$ the expansion above is exact in $\rho$. The full action contains further terms of order $s^2$ and $\psi^2$, including $s^2AA$, $\psi^2AA$ and couplings of $(s,\psi)$ to $\rho$ and to the gauge fields, which are the transverse couplings of Section~\ref{sec:BFmix} and are not of BF form. We do not claim equivalence of the quantum theories. That would require matching the normalizations and gauge transformations, the periodicity of $\rho$ (which descends from the compact angles of $SU(2)$), the treatment of its zero modes, and the global structure of the gauge group. Moreover, Eq.~\eqref{eq:NWBFscalar} is only the leading term in $s,\psi$. Integrating out $\rho$ instead gives
\begin{equation}
S_{\rm eff}[A]= -\frac{k}{2\pi}\int d^2w\,d^2w'\,F_{z\bar z}(w)\,G(w,w')\,F_{z\bar z}(w')~,\qquad G=\Box^{-1}~.
\label{eq:NWnonlocal}
\end{equation}
In two dimensions, this is related after gauge fixing to a mass term for the transverse gauge field. Eq.~\eqref{eq:NWnonlocal} is a statement about the classical effective action, valid near the big bang; that action is non-local on the worldsheet. On a compact worldsheet the constant mode $\rho_0$ must be separated before inverting $\Box$; it multiplies $\int F$, so integrating it imposes %$\int F=0$ for noncompact $\rho$, or 
flux quantization as $\rho$ is periodic. A similar flux quantization was discussed in the context of the bell CFT~\cite{Maldacena:2001ky},\cite{KounnasToumbasTroost}.

\paragraph{What the general analysis adds for Nappi--Witten.} That the worldsheet action near such singularities is nearly topological was observed for the black hole~\cite{Witten1991} and proposed more generally~\cite{Eguchi1991}. The analysis here shows that, for Nappi--Witten, this is not a special feature of the cosmological background but an instance of the general stabilizer mechanism:
\begin{itemize}
\item \emph{Origin.} The big bang is a fixed point of a one-dimensional twisted stabilizer of the asymmetric gauging (Section~\ref{sec:twisted}). The constraints $A_{\bar z}=-\tilde A_{\bar z}$, $\tilde A_z=-A_z$ that produce Eq.~\eqref{eq:NWBFscalar} are precisely the projection onto this stabilizer, and the BF rank, one, is its dimension.
\item \emph{Exactness.} At $s=\psi=0$ the action in Eq.~\eqref{eq:NWBFscalar} is exact in $\rho$. It is the stabilizer-restricted $K_R/K_R$ action, not merely its leading term, and by the consistent-truncation result of Section~\ref{sec:twisted} its classical solutions are solutions of the full model.
\item \emph{Prediction.} The same mechanism applies at the big crunch, without a separate expansion. At $\psi=s=\pi/2$, condition in Eq.~\eqref{eq:twistedstab} gives $\tilde\epsilon=\epsilon$, again a one-dimensional, non-null twisted stabilizer, so the crunch carries the same abelian BF structure.
\item \emph{Classification.} Both singular points are stabilizer points, not accidental ones, so they fall into the BF class rather than the chiral first-order class.
\item \emph{Geometry versus worldsheet.} The curvature near the big bang depends on the direction of approach (Figure~\ref{fig:curvNW}), whereas the worldsheet description at the point is fixed by the stabilizer alone. What controls the description at the singularity is the unbroken twisted gauge symmetry, not the target space curvature.
\end{itemize}
%Which of these applies is part of the global question just mentioned.

\section{When does \texorpdfstring{$\det\Sigma=0$}~ produce target space singularities?}
\label{sec:metric}

This section relates the failure of elimination to spacetime singularities and curvature singularities in three steps. First, $\det\Sigma=0$ says only that the elimination of the gauge fields fails. Second, a pole of $\Sigma^{-1}$ reaches $E=G+B$, with $G$ the metric tensor and $B$ the Kalb-Ramond tensor, only if it survives contraction with the currents. Third, a pole of the metric $G$ produces a curvature singularity only if a curvature invariant is singular there:
\begin{equation*}
\det\Sigma=0\ \not\Rightarrow\ G\text{ pole}\ \not\Rightarrow\ R\text{ singular}~,
\end{equation*}
while conversely a curvature singularity at a finite point of $G$ does imply $\det\Sigma=0$, as we show in Section~\ref{sec:converse}. Approaching the locus, the eliminated description applies; exactly on it, the first-order description of Sections~\ref{sec:main} and~\ref{sec:strat} applies.

\subsection{The singular part of \texorpdfstring{$\Sigma^{-1}$}~}
Write $J^a_z=R^a_\mu\partial X^\mu$ and $J^a_{\bar z}=L^a_\nu\bar\partial X^\nu$, with $R$ and $L$ the right- and left-invariant forms, and $E_{\mu\nu}=G_{\mu\nu}+B_{\mu\nu}$ with $S\supset\int E_{\mu\nu}\partial X^\mu\bar\partial X^\nu$. By Eq.~\eqref{eq:Seff}, $E$ is controlled by $\Sigma^{-1}$. Consider a simple rank drop along a transverse parameter $s$, with one-dimensional kernels,
\begin{equation}
\Sigma(s_0)v=0~,\qquad w^{T}\Sigma(s_0)=0~,\qquad c:=w^{T}\Sigma'(s_0)\,v\neq0 ~.
\end{equation}
Then
\begin{equation}
\Sigma(s)^{-1}=\frac{v\,w^{T}}{\lambda}+O(1)~,\qquad \lambda:=(s-s_0)\,c~,
\label{eq:sigmainv}
\end{equation}
independently of the normalizations of $v$ and $w$. The potentially divergent part of $E$ is
\begin{equation}
\Delta E_{\mu\nu}\;\sim\;\frac{\beta_\mu\,\alpha_\nu}{\lambda}~,
\qquad
\alpha_\nu:=v^aL^a_\nu~,\qquad
\beta_\mu:=w^aR^a_\mu ~.
\label{eq:pole}
\end{equation}
Its symmetric part sources the metric and its antisymmetric part the $B$-field:
\begin{equation}
\Delta G^{\rm sing}_{\mu\nu}\propto\frac{\alpha_\mu\beta_\nu+\alpha_\nu\beta_\mu}{2\lambda}~,
\qquad
\Delta B^{\rm sing}_{\mu\nu}\propto\frac{\beta_\mu\alpha_\nu-\beta_\nu\alpha_\mu}{2\lambda}~.
\label{eq:GBsplit}
\end{equation}
The projections are evaluated along the approaching family, before setting $s=s_0$. The dilaton comes from the Gaussian determinant, $\Delta\Phi\sim C_\Phi\log|\det\Sigma|\sim C_\Phi\log|\lambda|$. This logarithm requires no current contraction, and the convention-dependent coefficient $C_\Phi$ does not affect it.

\subsection{The current-residue criterion}\label{sec:metricpole}
Let $\alpha=O(\lambda^{p})$ and $\beta=O(\lambda^{q})$ along the approaching family.
\begin{itemize}
\item[(a)] \emph{Scaling.} $\Delta E^{\rm sing}=O(\lambda^{p+q-1})$: divergent for $p+q<1$, finite and generically nonzero for $p+q=1$, and vanishing for $p+q>1$. A rank drop alone does not guarantee a divergence.
\item[(b)] \emph{Residue.} For $p+q<1$, the symmetric part of the leading residue $\beta_\mu\alpha_\nu$ sources the metric and the antisymmetric part the $B$-field. If the residue is antisymmetric, only $B$ diverges.
\item[(c)] \emph{Gauge directions.} If the direction supporting the pole is pure gauge, the divergence does not define a physical pole on the quotient.
\item[(d)] \emph{Stabilizer directions.} For $v,w\in\kt$, the eliminated metric may diverge as the locus is approached, as for the bell and the black hole. Exactly on the locus, the couplings reorganize into the $K/K$ structure in Eq.~\eqref{eq:factor}, which contains no $1/\lambda$ term. The divergence should not be extrapolated through the locus.
\end{itemize}
In summary, approaching the locus a pole of $\Sigma^{-1}$ produces a possible $G+B$ divergence according to (a)--(c), whereas exactly on the locus
\begin{equation}
\Sigma(g_0)\text{ null direction}\ \Rightarrow\ \text{elimination invalid}\ \Rightarrow\
\begin{cases}
K/K\ (\text{BF at }O(\phi)), & \text{stabilizer}~,\\
\text{twisted first-order}, & \text{accidental}~.
\end{cases}
\label{eq:metriccrit}
\end{equation}
\subsection{From metric poles to curvature: the residue ladder}
\label{sec:ladder}\label{sec:ladderresult}
For two-dimensional targets with a simple rank drop ($c\neq0$ in Eq.~\eqref{eq:sigmainv}), the curvature can be determined in closed form at leading order. %This covers the Lorentzian $SL(2,\mathbb R)_k/U(1)$ black hole, but not the bell, where the transverse zero of $\Sigma$ is quadratic (Section~\ref{rem:definite}). 
Let the locus be $\mathcal S=\{\lambda=0\}$ with $n:=d\lambda\neq0$, and
\begin{equation}
G_{\mu\nu}=\bar G_{\mu\nu}+\frac{H_{\mu\nu}}{\lambda}+O(\lambda^{0})~,
\qquad
H_{\mu\nu}=\alpha_{(\mu}\beta_{\nu)}~,
\end{equation}
the symmetric residue of Eq.~\eqref{eq:pole}; the antisymmetric part enters $B$, not the connection. In the \emph{constant-data model}, $H$ and $\bar G$ are taken covariantly constant at leading order, and all contractions are in $\bar G$. For a rank-one residue $H=uu^{T}$, choose $\bar G=\mathrm{diag}(\varepsilon_0,\varepsilon_1)$, $\varepsilon_i=\pm1$, and $\lambda=x^0$. The metric $\bar G+uu^T/\lambda$ is then an explicit $2\times2$ matrix, and its Ricci scalar is, in either signature,
\begin{equation}
R(\lambda)\;=\;-\,\frac{\Delta_{n,u}\,\big(3u^{2}+4\lambda\big)}{2\,\lambda^{2}\,\big(u^{2}+\lambda\big)^{2}}~,\qquad
\Delta_{n,u}:=n^{2}u^{2}-(n\cdot u)^{2}~.
\label{eq:Rexact}
\end{equation}
Define the degeneracy depth of $H$ as $0$ if $\det H\neq0$, $1$ if $H=uu^T$ with $u^2\neq0$, and $2$ if $H=uu^T$ with $u^2=0$. The maximal pole order of $R$ is one plus the depth:
\begin{center}
\begin{tabular}{c|c|c}
metric residue & $R$ & vanishes if and only if\\\hline
$\det H\neq0$ & $-\,n^TH^{-1}n/\lambda$ & $n$ null for $H^{-1}$\\
$H=uu^{T},\ u^{2}\neq0$ & $-\tfrac32\,\Delta_{n,u}\,u^{-2}\lambda^{-2}$ & $u\parallel n$\\
$H=uu^{T},\ u^{2}=0$ & $2(n\cdot u)^2\lambda^{-3}$ (exact) & $n\cdot u=0$
\end{tabular}
\end{center}
The two rank-one rows follow from Eq.~\eqref{eq:Rexact} by inspection. For $u\parallel n$, $\Delta_{n,u}=0$ and $R\equiv0$: a pole along the normal can be removed by redefining the normal coordinate. In the nondegenerate case the naive $\lambda^{-2}$ terms cancel (Appendix~\ref{app:curv}). Within this approximation, the ladder inverts naive power counting: the more degenerate the residue, the stronger the singularity.

\paragraph{Scope.} The ladder is a statement about the constant-data model, not a universal classification of curvature singularities. Moreover, the residue is not arbitrary: for a simple rank drop it is the symmetrized product $H_{\mu\nu}=\alpha_{(\mu}\beta_{\nu)}$ of the two current projections in Eq.~\eqref{eq:pole}. In two dimensions this constrains which rows can occur:
\begin{itemize}
\item $\det H=-\tfrac14(\alpha\wedge\beta)^2\le0$. The nondegenerate row therefore requires $\alpha$ and $\beta$ independent and has an indefinite residue.
\item The rank-one rows require $\alpha\parallel\beta$, with $u\propto\alpha$. The null row requires in addition that $\alpha$ be null, which needs a Lorentzian target.
\end{itemize}
Among our examples, only the nondegenerate row is realized. In the Lorentzian black hole, $ds^2\propto-du\,dv/(1-uv)$ with $\lambda\propto\Sigma_{\rm ax}\propto1-uv$, so the residue $\propto du\,dv$ is nondegenerate and $R\propto1/(1-uv)$ is a simple pole, as the first row predicts. The parabolic locus has $H=0$, and the bell and Nappi--Witten lie outside the assumptions: the bell has a non-simple zero, and Nappi--Witten has a four-dimensional target with an isolated singular point. Whether the rank-one rows, and in particular the null row, are realized by gauged WZW geometries is left open.

Null geometry, which already controls the accidental sector through the isotropy of $\h^{\perp}$, reappears in target space as the condition for maximal enhancement; the two null structures live in different spaces, and we do not identify them.

\subsection{Illustrations}\label{sec:illustrations}
\paragraph{Bell and black hole.} For the bell~\cite{Kiritsis:1991zt} and the Lorentzian black hole~\cite{Witten1991}, the current residue survives, and the eliminated metric and dilaton diverge on approach; exactly at the locus, the stabilizer sector applies.

\paragraph{Parabolic locus.} Approach the accidental locus of Section~\ref{ex:sl2} along $g(\eta,x)=e^{\eta E}e^{xF}$, so that $\Sigma=2\eta x$ has a simple zero at $x=0$. The currents are
\begin{equation}
 J_{\bar z}^{T}=\sqrt2\,x\,\bar\partial\eta+O(x^2)~,
 \qquad
 J_z^{T}=\sqrt2\,\eta\,\partial x+O(x)~,
\end{equation}
so $p+q=1$ and $J^T_{\bar z}\Sigma^{-1}J^T_z=O(1)$. The accidental mode produces no $G+B$ pole along this family.

\paragraph{Other models.} In $G/G$, $\det\Sigma\equiv0$ but there is no eliminated metric. In Nappi--Witten, the singular point is a stabilizer point of the twisted kind (Section~\ref{sec:twisted}). It also illustrates that a degenerate $\Sigma$ gives a direction-dependent curvature pole rather than a uniform one: $\det\Sigma$ vanishes along every approach to the big bang, while $R$ diverges along generic directions and vanishes identically along $s=\psi$ (Figure~\ref{fig:curvNW}).

The examples are summarized as follows:
\begin{center}
\footnotesize
\setlength{\tabcolsep}{4pt}
\begin{tabular}{>{\raggedright\arraybackslash}p{0.25\textwidth}|c|>{\raggedright\arraybackslash}p{0.22\textwidth}|>{\raggedright\arraybackslash}p{0.27\textwidth}}
model & $\det\Sigma=0$ & geometry & local description at the locus\\\hline
bell fixed point & yes & singular locus & $U(1)/U(1)$, BF\\
Lorentzian black hole locus & yes & curvature singularity & $U(1)/U(1)$, BF\\
parabolic locus (accidental) & yes & no $G+B$ pole along the family & twisted first-order sector\\
$G/G$ & everywhere & no eliminated metric & centralizer $K/K$ everywhere\\
Nappi--Witten big bang/crunch & yes & cosmological singularity & BF $+$ scalar (abelian $K/K$ on the stabilizer directions)
\end{tabular}
\end{center}

\subsection{The converse: curvature singularities require degeneracy}\label{sec:converse}
%\yoav{I moved this subsection after the subsection about the third step described in the beginning of the section.}
Suppose $\det\Sigma(g_*)\neq0$ at some $g_*\in G$. Then $\kt_{g_*}\subset\ker\Sigma(g_*)=0$, so the gauge group acts locally freely near $g_*$, a smooth local slice exists, and the target is locally a smooth quotient. On it the currents, the WZW metric and $\Sigma^{-1}$ are smooth, so Eq.~\eqref{eq:Seff} and $\log\det\Sigma$ define smooth tensor fields $G_{\mu\nu}$, $B_{\mu\nu}$ and a smooth dilaton $\Phi$.

Smoothness of $G_{\mu\nu}$ alone does not make the curvature finite: a smooth metric that becomes degenerate has a singular inverse. We therefore also require that the induced metric is \emph{nondegenerate} on the quotient, that is, that the only null directions of the symmetric part of the eliminated form on $T_{g}G$ are the gauge-orbit directions. Then $G^{\mu\nu}$ is smooth as well, the Christoffel symbols and all curvature invariants are finite, and Weyl rescalings by the smooth dilaton preserve this.

We have not derived nondegeneracy from $\det\Sigma\neq0$ in general, so we state it as an assumption. Two pieces of evidence support it:
\begin{itemize}
\item It holds in all examples of this paper.
\item For the split Cartan gauging of $SL(3,\mathbb R)$ (Section~\ref{ex:chiralSL3}), we checked numerically at random points with $\det\Sigma\neq0$ that the symmetric part of the eliminated form has exactly $\dim H$ null directions. This includes points where $\Sigma+\Sigma^T$ is singular, so nondegeneracy is not controlled by the symmetric part of $\Sigma$.
\end{itemize}
Now we consider the contrapositive of the statement above. Under the assumption that the induced metric is nondegenerate, if a curvature invariant diverges along a family $g(s)\to g_*$ with $g_*$ a finite point of $G$, then
\begin{equation}
\det\Sigma(g_*)=0 ~.
\label{eq:converse}
\end{equation}

Equation \eqref{eq:converse} thus holds under two assumptions: $g_*$ is a finite point, and the induced metric is nondegenerate where $\det\Sigma\neq0$. The argument does not say which kind of zero mode is responsible. In the examples, singular loci contain stabilizer points while the purely accidental parabolic locus is regular (Section~\ref{sec:illustrations}). Whether every curvature singularity requires a stabilizer is open; accidental modes are not excluded by the argument. Singularities at infinity of a noncompact $G$ are also outside its scope.
\section{Discussion}
\label{sec:discussion}

\paragraph{What has been learned.} A breakdown of the sigma model need not be a breakdown of the worldsheet theory. The notion of resolution suggested here is weaker than smoothing the curvature but stronger than the existence of an exact CFT:
\begin{center}
\begin{tabular}{lp{0.78\textwidth}}
\textsc{Level I} & auxiliary-field singularity: $\det\Sigma=0$, and the sigma-model construction fails.\\
\textsc{Level II} & target space singularity: the $\Sigma^{-1}$ residue survives current contraction; curvature requires a separate test. Conversely, curvature singularities at finite $g$ require Level I, if the induced metric is nondegenerate.\\
\textsc{Level III} & worldsheet singularity: not implied by Levels I or II.
\end{tabular}
\end{center}
At Level I, we give a consistent topological description of the \emph{stabilizer} degrees of freedom and explain \emph{why} it is topological. On the stabilizer directions the action is exactly $K/K$ and a consistent classical truncation, with a BF coupling that persists in the full fluctuation expansion, because the symmetry obstructing the elimination also removes the local modes. In the language of consistent truncations, every $K/K$ solution solves the full equations, but the $K/K$ model is not the complete local dynamics at the singularity: transverse fluctuations remain dynamical. The description is also \emph{not automatic}:
\begin{equation}
\begin{aligned}
\text{unbroken (twisted) gauge symmetry} &\longrightarrow\ K/K\ \text{on stabilizer directions, BF at }O(\phi)~,\\
\text{null transverse directions} &\longrightarrow\ \text{accidental, chiral first-order couplings}.
\end{aligned}
\end{equation}
In this sense the mechanism resolves the \emph{description} of the singular locus. Dynamical decoupling of the stabilizer variables, and propagation through the would-be singularity, are not claimed. The latter would require control of global continuation, string scattering, quantum corrections and, in cosmology, the matching of states across the singular region.

\paragraph{Open problems.}
\begin{itemize}
\item \emph{Accidental sector.} The accidental couplings are generically chiral and not of BF form. Their classification beyond isolated examples, and the conditions under which they decouple from the BF block, remain open. The parabolic locus of $SL(2,\mathbb R)/U(1)$ is the minimal laboratory, and the $SL(3,\mathbb R)$ example shows chirality away from the normalizer $N_G(H)$.
\item \emph{Stabilizers and singularities.} Equation \eqref{eq:converse} shows that curvature singularities require degeneracy, assuming nondegeneracy of the induced metric; a general proof of that assumption is open. Whether they require a stabilizer, or can be supported by accidental modes alone, is open.
\item \emph{Global aspects.} All results are local. On closed worldsheets, large gauge transformations, scalar periodicities and flux sectors must be treated separately. How the point-dependent $K/K$ sectors assemble into the exact topological sector of~\cite{MooreRabinoviciSingh} is a concrete question; our description is local and semiclassical, theirs global and exact.
\item \emph{Beyond the classical stabilizer sector.} Classically, and for constant $g_0$, the stabilizer sector is exactly $K/K$. Open questions are its coupling to transverse fluctuations at higher order, the $q$-dependent local measure and dilaton factor $\log\det\Sigma_{\m\m'}(g_0q)$ from eliminating the auxiliary gauge fields, the dynamical corrections from loops of propagating transverse fields, and other worldsheet quantum corrections, with $G/G$ as the benchmark where the local structure extends to an exact TFT.
\item \emph{Curvature.} Whether the rank-one (including null) rungs of the ladder are realized in gauged WZW geometries; the varying-residue completion ($\bar\nabla H/\lambda$ terms), higher-dimensional targets, the calibration of the $\Sigma$-parameter against a geometric transverse coordinate, and dilaton-improved beta-function combinations remain to be done.
\end{itemize}

\paragraph{A broader perspective.} Some exact-CFT singularities may be transition loci between different effective descriptions of the same worldsheet theory: geometric away from the locus, topological or non-local at it. This paper establishes the mechanism in the stabilizer class; it does not establish a universal resolution theorem.

\section*{Acknowledgments}
We thank Ofer Aharony, Matthias Gaberdiel, Ji Hoon Lee, Greg Moore, Eliezer Rabinovici, Konstantinos Sfetsos and Shimon Yankielowicz for discussions and correspondences.
The work of YO is supported by the Israeli Science Foundation Quantum Science and Technology Grant No.1265/26, the German
Israeli Foundation For Scientific Research \& Development (GIF) Grant No. G-3013-303.7/202,
the US-Israel Binational Science Foundation (BSF) Grant No. 2022110, and the Israel Ministry of Science. YZ is supported by the Israel Science
Foundation Grant No. 1099/24. Claude Code and ChatGPT have been used for some editing, figures, and for checking
the rigor of the claims.
% TODO (authors): decide on an AI-use statement in line with journal policy.

\appendix

\section{Details of the expansion}
\label{app:details}

\subsection{Conventions and gauge invariance of the BF block}
\label{app:gauge}
We use Hermitian generators, $[T_a,T_b]=if^{c}{}_{ab}T_c$, with $f$ real and totally antisymmetric in an orthonormal basis, and $h=e^{i\varepsilon}$.

\paragraph{Gauge transformation of \texorpdfstring{$A$}~.} The transformation in Eq.~\eqref{eq:gauge} is fixed by invariance of the action in Eq.~\eqref{eq:action}. For abelian $\h$, $\delta J_z=i\Sigma\,\partial\varepsilon$ and $\delta J_{\bar z}=-i\Sigma\,\bar\partial\varepsilon$, so the $\Sigma$-dependent terms cancel only for $\delta A=-i\,d\varepsilon$. The homogeneous part, $\delta A=i[A,\varepsilon]$, makes $A^a_{\bar z}\Sigma_{ab}A^b_z$ invariant, since $\Sigma(h^{-1}gh)$ transforms with $\Ad_h$ on both indices. The ordering in Eq.~\eqref{eq:action}, with the mass term written as $A_{\bar z}\Sigma A_z$, is the one compatible with the current assignment: for non-abelian $\h$, $\delta J^a_z=i\Sigma_{ab}\partial\varepsilon^b$ while $\delta J^a_{\bar z}=-i\Sigma_{ba}\bar\partial\varepsilon^b$.

\paragraph{Residual \texorpdfstring{$K$}~ symmetry.} For $h\in K$, $h$ commutes with $g_0$, so $g_0e^{i\phi}\to g_0e^{i\,h^{-1}\phi h}$, that is, $\delta\phi=i[\phi,\varepsilon]$. With $\delta A=i[A,\varepsilon]-i\,d\varepsilon$, the field strength in Eq.~\eqref{eq:F} transforms as $\delta F=i[F,\varepsilon]$; the inhomogeneous terms cancel by the Jacobi identity precisely for the relative sign in Eq.~\eqref{eq:F}. Hence
\begin{equation}
\delta\Tr(\phi F)=i\Tr\big([\phi,\varepsilon]F+\phi[F,\varepsilon]\big)=0 ~.
\end{equation}
As a check, the $O(\phi A\varepsilon)$ variation of Eq.~\eqref{eq:BFassembly} vanishes for $\delta A^a=-i\partial\varepsilon^a$: the term from the currents, $\mp f_{abc}A^a\phi^b\partial\varepsilon^c$, cancels the term from the cubic vertex.

\paragraph{Real forms.} For real forms such as $\mathfrak{sl}(2,\mathbb R)$ we use a real basis and $g=g_0e^{\Phi}$ with real $\Phi$. The component formulas are obtained by analytic continuation.

\subsection{Schur-complement algebra}
\label{app:schur}
For general fluctuations, in the $\kt\oplus\m$ splitting,
\begin{equation}
\Sigma(\phi)=
\begin{pmatrix}
C(\phi_{\kt})+O(\phi^2) & B(\phi)+O(\phi^2)\\[1mm]
B'(\phi)+O(\phi^2) & M+O(\phi)
\end{pmatrix},
\qquad M=\Sigma_{\m\m}(g_0)~,
\end{equation}
where $C$ is the $\kt$-block of Section~\ref{sec:BF}, and $B,B'$ are linear in the transverse fluctuations and vanish for $\kt$-valued ones, by Eq.~\eqref{eq:factor}. If $M$ is invertible, the $A^{\m}$ equations are algebraic and their solution is local. Elimination produces current-current terms $J^{\m}M^{-1}J^{\m}$, which are two-derivative and contribute to the sigma-model metric, a Schur-complement correction $A^{\kt}B M^{-1}B'A^{\kt}=O(\phi^2)$ to the $\kt$-block, and mixed $J^{\m}$--$A^{\kt}$ terms.

\subsection{Technical derivations}\label{app:technical}

\paragraph{Kernel.} By nondegeneracy on $\h$, $\ker\Sigma(g_0)=\{X\in\h:P_\h(\Ad_{g_0}-1)X=0\}$. If $Y=(\Ad_{g_0}-1)X=0$, then $X\in\kt$; otherwise $Y\in\h^{\perp}\setminus\{0\}$. Since $\Ad_{g_0}$ is an isometry and $\langle X,Y\rangle=0$, we have $0=\|\Ad_{g_0}X\|^2-\|X\|^2=2\langle X,Y\rangle+\langle Y,Y\rangle=\langle Y,Y\rangle$. The displacement map $D_R:\ker\Sigma/\kt\to\h^{\perp}$, $[X]\mapsto Y$, is well defined and injective, because its kernel is $\ker(\Ad_{g_0}-1)\cap\h=\kt$.

\paragraph{Left kernel.} By invariance, $\Sigma^T=P_\h(\Ad_{g_0}^{-1}-1)|_\h=\Sigma(g_0^{-1})$. Since $(\Ad_{g_0}^{-1}-1)X=-\Ad_{g_0}^{-1}(\Ad_{g_0}-1)X$,
\begin{equation}
(\Ad_{g_0}^{-1}-1)X\perp\h\iff(\Ad_{g_0}-1)X\perp\Ad_{g_0}\h ~.
\end{equation}
Both kernels contain $\kt$, and they coincide if $\Ad_{g_0}\h=\h$. By Eq.~\eqref{eq:EL}, the right kernel obstructs $A_z$ and the left kernel $A_{\bar z}$.

\paragraph{Witt bound.} $D_L$ is defined in the same way at $g_0^{-1}$, which has the same stabilizer. For $Y_1,Y_2\in\mathrm{im}\,D_R$, linearity gives $Y_1+Y_2\in\mathrm{im}\,D_R$, so $0=\langle Y_1+Y_2,Y_1+Y_2\rangle=2\langle Y_1,Y_2\rangle$. The image is totally isotropic, hence of dimension at most $w(\h^{\perp})$, which gives Eq.~\eqref{eq:witt}.

\paragraph{Witt index.} Let $V$ be a real vector space with a nondegenerate symmetric form of signature $(n_+,n_-)$, and let $V=V_+\oplus V_-$ with $V_\pm$ positive/negative definite and orthonormal bases $e_i$, $f_j$. The vectors $e_i+f_i$, $i\le\min(n_+,n_-)$, span a totally isotropic subspace, so $w(V)\ge\min(n_+,n_-)$. Conversely, a totally isotropic $W$ meets $V_+$ trivially, since a nonzero vector of $V_+$ has positive norm; hence $\dim W\le\dim V-\dim V_+=n_-$, and likewise $\dim W\le n_+$. Thus $w(V)=\min(n_+,n_-)\le\lfloor\dim V/2\rfloor$, and for $V=\h^{\perp}$, $\dim V=\dim G-\dim H$.

\paragraph{Stabilizer block.} $\Ad_{g_0}$ is an automorphism, so $\kt$ is a subalgebra. It preserves $\kt^{\perp}$: for $X\in\kt^{\perp}$ and $Y\in\kt$, $\Tr(\Ad_{g_0}X\cdot Y)=\Tr(X\cdot\Ad_{g_0}^{-1}Y)=\Tr(XY)=0$. Eq.~\eqref{eq:stabblock} follows from trace invariance.

\paragraph{$G/G$ gauge slice.} Under $g\mapsto h^{-1}gh$ with $h=e^{\epsilon}$, $\delta(i\phi)=(1-\Ad_{g_0}^{-1})\epsilon+O(\epsilon\phi)$. Since $\ker(1-\Ad_{g_0}^{-1})=\kt$ and $\Ad_{g_0}$ preserves $\m=\kt^{\perp}$, the restriction $(1-\Ad_{g_0}^{-1})|_{\m}$ is invertible. The $\m$-components of $\epsilon$ therefore reach the local slice $\phi^{\m}=0$, while the $\kt$-components survive as the residual $K$ symmetry. Globally, Weyl identifications are not seen by the local slice. On the slice, the currents of $A^{\m}$ vanish at leading order. The counting is then: $\dim\g$ scalars minus $\dim\m$ gauge parameters, with the remaining $(\phi^{\kt},A^{\kt})$ BF system carrying no local degrees of freedom.

\paragraph{Rank-one inverse.} Eq.~\eqref{eq:sigmainv} follows from block inversion in a basis adapted to the null pair $(v,w)$, where the relevant Schur complement is $(s-s_0)c+O((s-s_0)^2)$. Equations \eqref{eq:pole} and \eqref{eq:GBsplit} follow by substitution into Eq.~\eqref{eq:Seff}.

\subsection{Curvature computations}
\label{app:curv}
For $G=\bar G+uu^T/\lambda$, the Sherman--Morrison formula gives
\begin{equation}
G^{\mu\nu}=\bar G^{\mu\nu}-\frac{u^\mu u^\nu}{\lambda+u^2}~.
\end{equation}
So for $u^2\neq0$ the inverse metric stays finite as $\lambda\to0$, while for $u^2=0$ it acquires a $1/\lambda$ pole; this is the algebraic origin of the enhanced null rung. Equation \eqref{eq:Rexact} follows from a direct computation with $n_\mu=(1,0)$ and $u_\mu=(a,b)$, giving $n^2=\varepsilon_0$, $n\cdot u=\varepsilon_0a$ and $u^2=\varepsilon_0a^2+\varepsilon_1b^2$, and has been checked against the component-wise curvature in both signatures. For $u$ tangential, the metric is the warped product $\varepsilon\,d\lambda^2+(1+u_t^2/\lambda)\,dy^2$, with curvature $-2f''/f$; for $u$ normal, it is $f(\lambda)d\lambda^2+dy^2$, which is flat. For $\det H\neq0$ the metric is asymptotically conformal to $H$ with factor $\lambda^{-1}$, and a direct computation for $G=\bar G+u_{(\mu}v_{\nu)}/\lambda$ gives $\lambda R\to-n^TH^{-1}n$ in both signatures, including residues with a null leg. The pole order is invariant under reparametrizations $\lambda\to f(\lambda)$ with $f'(0)\neq0$. A quantitative comparison with the black hole divergence requires first identifying the admissible geometric transverse coordinate corresponding to the $\Sigma$-parameter, which we do not carry out.

\subsection{Explicit null vectors in the \texorpdfstring{$SL(3,\mathbb R)$}~ example}\label{app:chiralSL3}
For the background of Section~\ref{ex:chiralSL3},
\begin{equation}
 Y_R=\sqrt6\begin{pmatrix}0&1&-1\\0&0&-1\\0&0&0\end{pmatrix}~,\qquad
 Y_L=\frac{\sqrt6}{2}\begin{pmatrix}0&0&0\\1&0&1\\-1&0&0\end{pmatrix}~,
\end{equation}
both nonzero with $\Tr(Y_R^2)=\Tr(Y_L^2)=0$.

\bibliographystyle{JHEP}
\bibliography{ref}

\end{document}